\documentclass[twocolumn, journal]{IEEEtran}
\IEEEoverridecommandlockouts

\usepackage{comment}
\usepackage{color}
\usepackage{amsmath,amssymb,amsthm,amsfonts} 
\usepackage{cite}
\usepackage{algorithm,algorithmic}
\usepackage{array,booktabs}
\usepackage{graphicx}
\usepackage{stfloats}
\usepackage{microtype}
\usepackage[hidelinks]{hyperref}
\graphicspath{{./}{final_version/}}
\allowdisplaybreaks[1]

\newtheorem{prop}{Proposition}
\newcolumntype{L}[1]{>{\raggedright\arraybackslash}p{#1}}
\newcolumntype{C}[1]{>{\centering\arraybackslash}p{#1}}

\title{Quantifying the Value of Communication-Waveform Knowledge in Cell-Free OFDM-ISAC}
\author{Peng Jiang, Rang Liu,~\IEEEmembership{Member,~IEEE}, Qian Liu,~\IEEEmembership{Member,~IEEE}, Ming Li,~\IEEEmembership{Senior Member,~IEEE}, and~Robert~Schober,~\IEEEmembership{Fellow,~IEEE}
\thanks{P. Jiang, Q. Liu, and M. Li are with Dalian University of Technology, Dalian 116024, China (e-mail: pengjiang@mail.dlut.edu.cn; qianliu@dlut.edu.cn; mli@dlut.edu.cn).}
\thanks{R. Liu and R. Schober are with Friedrich-Alexander-Universit\"at Erlangen-N\"urnberg (FAU), Erlangen 91058, Germany (e-mail: rang.liu@fau.de; robert.schober@fau.de).}

}

\begin{document}

\maketitle
\pagestyle{empty}
\thispagestyle{empty}

\begin{abstract}

In multistatic integrated sensing and communication (ISAC),
a sensing processor may know the communication waveform
realizations, only their transmit covariance, or neither.
This paper quantifies how different
knowledge conditions affect target localization and velocity
estimation in cell-free orthogonal frequency-division
multiplexing (OFDM) ISAC.
For known access-point (AP)-specific probing signals,
we consider known-waveform (KW), known-covariance (KC),
and unknown-covariance (UC) conditions.
We first derive the respective
position--velocity Cram\'er--Rao bounds (CRBs) that retain
the cross-AP echo correlations induced by shared user data
and account for unknown link-specific scattering coefficients.
For given precoders under the adopted
statistical models, we establish the CRB ordering and
quantify the separate effects of unavailable waveform
realizations and covariance uncertainty.
Building on these bounds, we develop successive convex
approximation algorithms for joint communication and sensing
precoding to minimize the weighted position--velocity CRB
subject to a downlink sum-rate requirement and per-AP
power constraints.
Numerical results, supported by likelihood-based estimation,
quantify the gains in position and velocity estimation enabled by additional communication-waveform knowledge,
examine their dependence on communication-rate requirements,
and evaluate the associated receiver-side signaling overhead.

\end{abstract}

\section{Introduction}
\label{sec:introduction}

Integrated sensing and communication (ISAC) enables wireless networks to reuse transmitted signals and infrastructure for environmental sensing \cite{Liu_JSAC_2022,Liu_WCM_2023,ZhangVTM2021}. In cell-free networks, geographically distributed access points (APs) can jointly serve communication users and collect multistatic target echoes  \cite{EmSP2021,WZQTVT2024,CFISAC_Survey_2026}. Combined with orthogonal frequency-division multiplexing (OFDM), these distributed observations carry the spatial, delay, and Doppler information needed for target localization and velocity estimation. Exploiting these sensing benefits requires coordinated transmission and joint processing of the echoes collected across APs.

Existing studies have developed joint sensing and communication beamforming \cite{AATcom2025}, detection-oriented power allocation \cite{Behdad_TWC_2024}, and AP coordination \cite{cellfreeisac} for cell-free ISAC, together with learning-based designs \cite{add_ref1,Demirhan_SPAWC_2024,Wang_HetGNN_2024,Lian_TWC_2026} and cooperative precoding across APs and cells \cite{Glob2023WS,Babu_TWC_2024,Lou_TCOM_2025}. Complementary work has investigated joint localization and velocity estimation with Cramér–Rao bound (CRB) analysis \cite{WZHICASSP,Xia_TCOM_2026}, direct localization \cite{Gao_JSAC_2023},
synchronization uncertainty \cite{Xiu_TWC_2026}, target association \cite{Yu_ICC_2025}, and sensing-oriented power allocation \cite{Nguyen_Asilomar_2024}. These studies establish the benefits of distributed geometry, cooperative processing, and coordinated resource allocation. The system and design features of representative studies are summarized in Table~\ref{tab:related_work}.

Another important  factor governing multistatic sensing performance is the information regarding the communication waveform available at the sensing receiver. In a cell-free deployment, the sensing processor may operate separately from the transmitting APs and thus may not have direct access to the transmitted user symbols. Sharing these symbols requires frequent information exchange, whereas the transmit covariance can be reused as long as the communication precoders remain unchanged. Consequently, in practice, the sensing processor may know the instantaneous communication waveform, only its transmit covariance, or neither. These different knowledge conditions lead to different statistical models for extracting sensing information from the communication echoes.

Recent studies have investigated sensing with incomplete knowledge of the transmitted communication waveform. The CRB–rate tradeoff was investigated for known deterministic probing signals and communication signals whose covariance, but not instantaneous realizations, is available at the sensing receiver \cite{Song_TWC_2026}. Related studies examined partial symbol knowledge in the presence of clutter \cite{Rivetti_arXiv_2026} and the impact of imperfect data references on OFDM sidelobes and target detection \cite{Keskin_2026}. However, how receive-side waveform knowledge affects cooperative multistatic sensing with correlated communication echoes remains unclear.

    In the cell-free OFDM-ISAC architecture considered in this paper, multiple APs transmit known AP-specific probing sequences alongside precoded communication signals carrying shared user data. The probing sequences facilitate transmit-link association \cite{Jiang_AP_ZC}, while the shared user data induce correlations among communication echoes from different APs. Moreover, each bistatic link involves an unknown scattering coefficient that must be accounted for in position–velocity estimation. Evaluating the impact of waveform knowledge therefore requires a joint treatment of cross-AP echo correlations and scattering uncertainty. In particular, it is important to distinguish the sensing information differences caused by the lack of waveform and transmit covariance knowledge, respectively.

\begin{table}[!t]
\centering
\caption{Comparison of representative networked
and cell-free ISAC studies.}
\label{tab:related_work}
\scriptsize
\setlength{\tabcolsep}{1.0pt}
\renewcommand{\arraystretch}{1.10}
\begin{tabular}{@{}
C{0.11\columnwidth}
C{0.14\columnwidth}
C{0.17\columnwidth}
C{0.16\columnwidth}
C{0.19\columnwidth}
C{0.17\columnwidth}
@{}}
\toprule
\textbf{Ref.} &
\shortstack{\textbf{Multiple}\\ \textbf{transmitters}} &
\shortstack{\textbf{Spatial}\\\textbf{multiplexing}} &
\shortstack{\textbf{Theoretical}\\\textbf{analysis}} &
\shortstack{\textbf{Waveform /}\\\textbf{design}} &
\shortstack{\textbf{Comm. impact}\\\textbf{on sensing}} \\
\midrule

\cite{AATcom2025}
    & $\checkmark$ & $\checkmark$ & $\circ$
    & $\checkmark$ & $\checkmark$ \\

\cite{Behdad_TWC_2024}
    & $\checkmark$ & $\checkmark$ & $\circ$
    & $\checkmark$ & $\checkmark$ \\

\cite{cellfreeisac}
    & $\checkmark$ & $\checkmark$ & --
    & $\checkmark$ & $\checkmark$ \\

\cite{add_ref1}
    & $\checkmark$ & $\checkmark$ & --
    & $\checkmark$ & $\checkmark$ \\

\cite{Glob2023WS}
    & $\checkmark$ & $\checkmark$ & --
    & $\checkmark$ & $\circ$ \\

\cite{Babu_TWC_2024}
    & $\checkmark$           & $\checkmark$ & --
    & $\checkmark$ & $\checkmark$ \\
    
\cite{WZHICASSP}
    & $\checkmark$ & $\checkmark$ & $\checkmark$
    & --           & $\circ$ \\

\cite{Xia_TCOM_2026}
    & $\checkmark$ & $\circ$      & $\checkmark$
    & --           & -- \\

\cite{Nguyen_Asilomar_2024}
    & $\checkmark$ & $\checkmark$ & $\checkmark$
    & $\circ$      & $\checkmark$ \\
        \cite{Rivetti_arXiv_2026}
    & --           & --           & $\checkmark$
    & --           & $\checkmark$ \\
\midrule
\textbf{Proposed}
    & $\checkmark$ & $\checkmark$ & $\checkmark$
    & $\checkmark$ & $\checkmark$ \\
\bottomrule
\end{tabular}

\vspace{0.5mm}
\begin{minipage}{0.98\columnwidth}
\scriptsize
\emph{Notes:} $\checkmark$ denotes explicit treatment,
$\circ$ denotes partial/indirect treatment, and ``--'' indicates that the feature is not considered.
\end{minipage}\vspace{-0.3 cm}
\end{table}

Receiver-side waveform knowledge also influences joint precoding. Communication and dedicated probing beams share the AP power budgets, while probing transmission can cause interference to downlink users. When the communication waveform is known, the communication beams can serve users while providing additional known excitation for sensing. When the waveform is unavailable, communication echoes instead contribute through the receive covariance, which provides statistical sensing information but also impairs the information obtained from known probing signals. Consequently, the preferred beam patterns and power allocation between communication and probing depend on the sensing processor's waveform knowledge, leading to different sensing–communication tradeoffs.

In this paper, we investigate how receiver-side communication-waveform knowledge affects position–velocity estimation and joint precoding in cell-free OFDM-ISAC. We consider three knowledge conditions: known-waveform (KW), known-covariance (KC), and unknown-covariance (UC). Our main contributions are summarized as follows.

\begin{enumerate}

\item \emph{\textbf{Sensing bounds and information-loss analysis:}} We derive Fisher information matrices (FIMs) and position–velocity CRBs for the three considered knowledge conditions, retaining cross-AP correlations and accounting for unknown link-specific scattering coefficients. For given precoders and the adopted statistical models, we establish the ordering of equivalent FIMs (EFIMs) and CRBs and quantify the information differences associated with the lack of waveform and transmit covariance knowledge, respectively.

\item \emph{\textbf{Knowledge-aware joint precoding:}} We formulate joint communication and sensing precoding problems that minimize a weighted position–velocity CRB subject to a downlink sum-rate requirement and per-AP power constraints. We develop successive convex approximation (SCA) algorithms tailored to the different precoder dependencies of the sensing bounds. For KW, the quadratic Gram structure of the FIM enables an affine matrix minorization and a convex CRB majorizer. For KC and UC, proximal local models of the complete CRB account for the precoder-dependent receive covariance, and candidate updates are accepted through a descent test for the original objective.

\item \emph{\textbf{Estimation and numerical evaluation:}} We further assess the derived bounds and precoding designs using likelihood-based target-state estimators and numerical experiments. Our results demonstrate that waveform knowledge improves the sensing–communication tradeoff, particularly under stringent communication-rate requirements, and changes the optimized spatial allocation between communication and probing. They also show that the benefits of waveform and covariance knowledge depend on the sensing geometry, especially when user–target directions overlap.


\end{enumerate}


\emph{Notation:} Scalars, vectors, and matrices are shown as italic,
bold lowercase, and bold uppercase letters. Superscripts
$(\cdot)^{T}$, $(\cdot)^{H}$, and $(\cdot)^\dagger$ denote
transpose, Hermitian transpose, and Moore--Penrose inverse.
Operators $\operatorname{tr}$, $\operatorname{vec}$,
$\operatorname{col}$, and $\operatorname{blkdiag}$ denote
trace, vectorization, vertical stacking, and block-diagonal
concatenation. We use $\Re\{\cdot\}$ and $\Im\{\cdot\}$ for
real and imaginary parts, respectively, $\mathbf{I}_N$ for the $N\times N$ identity matrix, $\mathbb{E}\{\cdot\}$ for statistical expectation, 
$\|\mathbf x\|_{\mathbf M}^2=\mathbf x^{H}\mathbf M\mathbf x$,
and $\langle\mathbf x,\mathbf y\rangle=\mathbf x^{H}\mathbf y$.  
 
\section{System Model and Receiver-Side Waveform Knowledge}
\label{sec:system_model}
We consider a cell-free OFDM-ISAC system with $T$ transmitting APs (Tx-APs), $R$ receiving APs (Rx-APs), $K$ single-antenna users, and one target. Each AP employs an $M$-element uniform linear array. The Tx-APs cooperatively serve the downlink users, while a sensing processor jointly processes the target echoes collected by the Rx-APs. The corresponding Tx-AP and Rx-AP index sets are $\mathcal T=\{1,\ldots,T\}$ and $\mathcal R=\{1,\ldots,R\}$, respectively. The known Tx-AP and Rx-AP positions are $\mathbf p_t=[x_t,y_t]^{T}$, $t \in \mathcal T$, and $\mathbf p_r=[x_r,y_r]^{T}$, $r \in \mathcal R$. The target state is defined by $\boldsymbol\vartheta =[x,y,v_{\mathrm{x}},v_{\mathrm{y}}]^{T}$, with position $\mathbf p=[x,y]^{T}$ and velocity $\mathbf v=[v_{\mathrm{x}},v_{\mathrm{y}}]^{T}$.

\subsection{Joint Sensing and Communication Signal Transmission}
To support simultaneous sensing and communication, each Tx-AP transmits the superposition of a dedicated deterministic probing signal and precoded user-data streams. Distinct, predetermined Zadoff–Chu (ZC) sequences are assigned to different Tx-APs to facilitate transmit-link association \cite{Jiang_AP_ZC}. 

We consider OFDM transmission with \(N_{\mathrm s}\) subcarriers and \(L\) symbols per coherent processing interval (CPI). The subcarrier and symbol indices are \(i\in\{0,\ldots,N_{\mathrm s}-1\}\) and \(l\in\{0,\ldots,L-1\}\), respectively. On resource element \((i,l)\), Tx-AP \(t\) transmits the signal vector
\begin{align}
\mathbf x_{t,i}[l]=\mathbf w_{t,i}^{\mathrm{s}}z_{t,i}[l]+\mathbf W_{t,i}^{\mathrm{c}}\mathbf s_i[l].
\label{eq:tx_signal_new}
\end{align}
Here, the first term is the dedicated sensing component, where \(z_{t,i}[l]\) is the unit-modulus symbol of the ZC sequence assigned to Tx-AP \(t\), and \(\mathbf{w}^{\mathrm{s}}_{t,i}\in\mathbb{C}^{M}\) is the corresponding sensing precoder.
The ZC sequences are predetermined, while the sensing precoders control their spatial illumination and power allocation. Both the sequences and the sensing precoders are known to the sensing processor under all considered waveform-knowledge conditions, providing a common known probing component.

The second term in \eqref{eq:tx_signal_new} is the communication component, where \(\mathbf{W}^{\mathrm{c}}_{t,i}\in\mathbb{C}^{M\times K}\) is the communication precoder with columns \(\mathbf{w}^{\mathrm{c}}_{t,i,k}\). All Tx-APs transmit the same user-symbol vector \(\mathbf{s}_i[l]\in\mathbb{C}^{K}\) using their respective precoders for downlink transmission.  This shared-symbol structure induces correlations among the communication signals transmitted by different APs, which must be accounted for in the multistatic sensing model. The symbols are independent across users and resource elements, zero-mean, and unit-power, satisfying
\(\mathbb{E}\{\mathbf{s}_i[l]\mathbf{s}_i^H[l]\}=\mathbf{I}_K\).
Unlike the deterministic probing component, the communication component is subject to the different waveform-knowledge conditions specified in Section II-D.

Since the probing symbols have unit modulus and the communication symbols are independent,  zero-mean, and unit variance, the sensing and communication powers add in expectation. The per-AP power constraint is
\begin{align} \mathcal{P}_t \triangleq  \sum_{i=0}^{N_s-1} \big( \left\|\mathbf{w}^{\mathrm{s}}_{t,i}\right\|_2^2 + \sum_{k=1}^{K} \left\|\mathbf{w}^{\mathrm{c}}_{t,i,k}\right\|_2^2\big) \le P_{t,\max}, \end{align}
where \(P_{t,\max}\) denotes the transmit-power budget of Tx-AP \(t\).
\subsection{Downlink Communication Model}

The Tx-APs cooperatively serve the downlink single-antenna users while
transmitting the probing signals. Let
$\mathbf h_{t,k,i}\in\mathbb C^M$ denote the channel from
Tx-AP $t$ to user $k$ on subcarrier $i$.
On resource element $(i,l)$, user $k$ receives
\begin{align}
y_{k,i}^{\mathrm c}[l]
&=\sum_{t\in\mathcal T}
\mathbf h_{t,k,i}^{H}\mathbf x_{t,i}[l]
+n_{k,i}^{\mathrm c}[l] \notag\\
&=\sum_{t\in\mathcal T}
\mathbf h_{t,k,i}^{H}\mathbf w_{t,i,k}^{\mathrm c}
s_{k,i}[l] +\sum_{j\ne k}
\sum_{t\in\mathcal T}
\mathbf h_{t,k,i}^{H}\mathbf w_{t,i,j}^{\mathrm c}
s_{j,i}[l] \notag\\
&\quad+\sum_{t\in\mathcal T}
\mathbf h_{t,k,i}^{H}\mathbf w_{t,i}^{\mathrm s}z_{t,i}[l]
+n_{k,i}^{\mathrm c}[l].
\label{eq:comm_received}
\end{align}
The four terms in the expansion represent the desired signal,
multiuser interference, interference from the probing signals,
and receiver noise, respectively. Here, $s_{j,i}[l]$ is the
$j$th entry of $\mathbf s_i[l]$, and $n_{k,i}^{\mathrm c}[l] \sim\mathcal{CN}(0,\sigma_{\rm c}^2)$ denotes the additive white Gaussian noise (AWGN).

The signal-to-interference-plus-noise ratio (SINR)
of user $k$ on subcarrier $i$ during OFDM symbol $l$ is
\begin{equation}
\operatorname{SINR}_{k,i}[l]
= \frac{|d_{k,i,k}|^2}{\sum_{j\ne k}|d_{k,i,j}|^2 + I^{\mathrm s}_{k,i}[l] + \sigma_c^2},
\label{eq:sinr_instantaneous}
\end{equation}
where $d_{k,i,j} \triangleq \sum_{t\in\mathcal T}\mathbf h_{t,k,i}^{H}\mathbf w^c_{t,i,j}$
is the effective gain of data stream $j$, and
$I^{\mathrm s}_{k,i}[l] \triangleq |\sum_{t\in\mathcal T}\mathbf h_{t,k,i}^{H}\mathbf w^{\mathrm s}_{t,i}z_{t,i}[l]|^2$
is the interference power from the probing signals. With the downlink channels
and precoders fixed within a CPI, the symbol-averaged rate of user $k$  on subcarrier $i$ satisfies
\begin{equation}
R_{k,i}
= \frac{1}{L}\sum_{l=0}^{L-1}
\log_2\!\left(1+\operatorname{SINR}_{k,i}[l]\right)
\geq
\log_2\!\left(1+\operatorname{SINR}_{k,i}\right),
\label{eq:rate_symbol_average}
\end{equation}
where the effective SINR is defined as
\begin{equation}
\operatorname{SINR}_{k,i}
\triangleq
\frac{|d_{k,i,k}|^2}
{\sum_{j\ne k}|d_{k,i,j}|^2 + \bar I^{\mathrm s}_{k,i} + \sigma_c^2},
\label{eq:sinr_effective}
\end{equation}
with $\bar I^{\mathrm s}_{k,i} \triangleq \sum_{l=0}^{L-1}I^{\mathrm s}_{k,i}[l]/L$.
The inequality in \eqref{eq:rate_symbol_average} follows
from Jensen's inequality and holds for arbitrary probing
sequences. Summing these bounds over users and averaging
over subcarriers yields the normalized sum-rate lower bound
\begin{equation}
R_{\mathrm c}
\triangleq
\frac{1}{N_{\mathrm s}}
\sum_{i=0}^{N_{\mathrm s}-1}\sum_{k=1}^{K}
\log_2\!\left(1+\operatorname{SINR}_{k,i}\right)
\leq
\frac{1}{N_{\mathrm s}}
\sum_{i=0}^{N_{\mathrm s}-1}\sum_{k=1}^{K}R_{k,i}.
\label{eq:sum_rate_new}
\end{equation}
We adopt this lower bound as a tractable, symbol-independent
communication-rate surrogate for precoder optimization. The resulting symbol-averaged rates are evaluated numerically in Section \ref{sec:simulation}.

\subsection{Multistatic Sensing Model}

The Rx-APs collect target echoes generated by both
the probing and communication signals. These observations
are jointly processed to estimate the target position and
velocity. On resource element $(i,l)$, the received echo
at Rx-AP $r$ is 
\begin{equation}
\mathbf y_{r,i}[l]
=
\sum_{t\in\mathcal T}
\beta_{t,r}
\mathbf G_{t,r}(i,l;\boldsymbol\vartheta)
\mathbf x_{t,i}[l]
+\mathbf z_{r,i}[l],
\label{eq:echo_new}
\end{equation}
where $\beta_{t,r}\in\mathbb C$ is the unknown complex scattering
coefficient of the Tx-AP-$t$--target--Rx-AP-$r$ link, and
$\mathbf z_{r,i}[l]\sim
\mathcal{CN}(\mathbf0,\sigma_r^2\mathbf I_M)$
is receiver AWGN. The propagation operator captures the spatial response and
the delay--Doppler phase shifts associated with the considered bistatic link:
\begin{align}
\mathbf G_{t,r}(i,l;\boldsymbol\vartheta)
={}&
\alpha_{t,r}
\mathbf a_r(\theta_r)\mathbf a_t^{T}(\theta_t)
e^{-\jmath2\pi f_i\tau_{t,r}}
e^{\jmath2\pi t_l\nu_{t,r}},
\label{eq:G_new}
\end{align}
where $\alpha_{t,r}$ is the large-scale amplitude attenuation,
and $\mathbf a_t(\theta_t)$ and $\mathbf a_r(\theta_r)$ are
the transmit and receive steering vectors, respectively.
Here, $f_i=i\Delta f$ and $t_l=lT_{\mathrm{sym}}$, with
$\Delta f=B/N_{\mathrm s}$ for bandwidth $B$ and
$T_{\mathrm{sym}}=1/\Delta f+T_{\mathrm p}$,
where $T_{\mathrm p}$ is the cyclic-prefix (CP) duration.
The bistatic delay and Doppler shift are related to the
target position and velocity by
\begin{align}
\tau_{t,r}
&=
(\|\mathbf p-\mathbf p_t\|_2
+\|\mathbf p-\mathbf p_r\|_2)/c,
\label{eq:delay}\\
\nu_{t,r}
&=
-(\mathbf u_t+\mathbf u_r)^{T}\mathbf v/\lambda,
\label{eq:doppler}
\end{align}
where $c$ is the speed of light, $\lambda$ is the carrier
wavelength, and
$\mathbf u_t=(\mathbf p-\mathbf p_t)/\|\mathbf p-\mathbf p_t\|_2$
and
$\mathbf u_r=(\mathbf p-\mathbf p_r)/\|\mathbf p-\mathbf p_r\|_2$
are the unit vectors pointing from the respective APs toward the target.
The model assumes synchronized APs, a sufficiently long CP,
and negligible intercarrier interference. 

For the subsequent sensing-bound analysis, we distinguish the
target state of interest from the unknown scattering parameters.
Collecting the link-specific coefficients as
$\boldsymbol\beta=
\operatorname{col}(\{\beta_{t,r}\}_{t,r})$,
we define the real parameter vector
\begin{equation}
\boldsymbol\eta
=
[\boldsymbol\vartheta^{T},\boldsymbol\xi^{T}]^{T},
\qquad
\boldsymbol\xi
=
[\Re\{\boldsymbol\beta\}^{T},
 \Im\{\boldsymbol\beta\}^{T}]^{T},
\label{eq:eta_new}
\end{equation}
where $\boldsymbol\vartheta =[x,y,v_{\mathrm{x}},v_{\mathrm{y}}]^{T}$ denotes the target-state vector of interest,  and $\boldsymbol{\xi}$ contains the scattering nuisance parameters.

To jointly represent the received echoes,
we define the bistatic channel matrix from Tx-AP $t$ to Rx-AP $r$ as
$\mathbf A_{t,r,i,l}
\triangleq \beta_{t,r}\mathbf G_{t,r}(i,l;\boldsymbol\vartheta)
\in\mathbb C^{M\times M}$.
For each Rx-AP $r$, horizontally concatenating these matrices
over the Tx-APs gives
\begin{equation}
\mathbf A_{r,i,l}
=
[\mathbf A_{1,r,i,l},\ldots,\mathbf A_{T,r,i,l}]
\in\mathbb C^{M\times TM}.
\end{equation}
Vertically stacking the resulting matrices over the Rx-APs yields
\begin{equation}
\mathbf A_{i,l}
=
\operatorname{col}
\bigl(\{\mathbf A_{r,i,l}\}_{r\in\mathcal R}\bigr)
\in\mathbb C^{RM\times TM}.
\end{equation}
The $M\times M$ block in block row $r$ and block column $t$
of $\mathbf A_{i,l}$ is $\mathbf A_{t,r,i,l}$ and
contains the scattering coefficient $\beta_{t,r}$.

We next separate the probing and communication contributions
in the stacked propagation model. Define the stacked communication precoder
and transmitted waveform as
\begin{align}
\overline{\mathbf W}_i^{\mathrm c}
&=
\operatorname{col}
(\{\mathbf W_{t,i}^{\mathrm c}\}_{t\in\mathcal T}),\\
\overline{\mathbf x}_i^{\mathrm c}[l]
&\triangleq
\overline{\mathbf W}_i^{\mathrm c}\mathbf s_i[l].
\label{eq:stacked_comm_waveform}
\end{align}
The shared symbol vector $\mathbf s_i[l]$ preserves the
cross-AP dependence induced by cooperative transmission.
The stacked target echo generated by the AP-specific
probing signals is
\begin{equation}
\boldsymbol\mu_{i,l}^{\mathrm z}
=
\operatorname{col} (
\{
\sum_{t\in\mathcal T}
\mathbf A_{t,r,i,l}
\mathbf w_{t,i}^{\mathrm s}z_{t,i}[l]
\}_{r\in\mathcal R}
).
\end{equation}

Finally, let
$\mathbf y_{i,l}
=\operatorname{col}(\{\mathbf y_{r,i}[l]\}_{r\in\mathcal R})$
and
$\mathbf z_{i,l}
=\operatorname{col}(\{\mathbf z_{r,i}[l]\}_{r\in\mathcal R})$.
The stacked noise follows
$\mathbf z_{i,l}\sim
\mathcal{CN}(\mathbf0,\mathbf C_{\mathrm z,i,l})$, with
\begin{equation}
\mathbf C_{\mathrm z,i,l}
=
\operatorname{blkdiag}
(\{\sigma_r^2\mathbf I_M\}_{r\in\mathcal R}).
\end{equation}
Substituting the two transmit components into
\eqref{eq:echo_new} and stacking the Rx-AP observations yields
\begin{equation}
\mathbf y_{i,l}
=
\boldsymbol\mu_{i,l}^{\mathrm z}(\boldsymbol\eta)
+
\mathbf A_{i,l}(\boldsymbol\eta)
\overline{\mathbf x}_i^{\mathrm c}[l]
+
\mathbf z_{i,l}.
\label{eq:stacked_observation}
\end{equation}
The first two terms in \eqref{eq:stacked_observation} are the
probing- and communication-induced target echoes, respectively.
Both depend on \(\boldsymbol{\eta}\) through the target state and the scattering coefficients.

\subsection{Receiver-Side Communication-Waveform Knowledge}
\label{subsec:knowledge}
Unlike the predetermined probing inputs, the communication waveform varies with the transmitted data symbols and may not be fully known at the sensing processor. Acquiring and sharing its instantaneous realization across distributed transmitters can incur considerable signaling and processing overhead. Accordingly, we consider three levels of communication-waveform knowledge: the instantaneous waveform is available, only its second-order statistics are available, or even these statistics are unknown.

\subsubsection{Known-Waveform (KW) Case}
The sensing processor knows the communication waveform
$\overline{\mathbf x}_i^{\mathrm c}[l]$ on every resource
element, either directly or through knowledge of
$\overline{\mathbf W}_i^{\mathrm c}$ and $\mathbf s_i[l]$.
The communication waveform can therefore be treated as a
deterministic probing input and used alongside the ZC
signals for target-state estimation.

\subsubsection{Known-Covariance (KC) Case}
The communication waveform is unavailable, but the sensing
processor knows its global transmit covariance
\begin{align}
\mathbf Q_i^{\mathrm c}
&\triangleq
\mathbb E\big\{
\overline{\mathbf x}_i^{\mathrm c}[l]
\big(\overline{\mathbf x}_i^{\mathrm c}[l]\big)^H
\big\} = \overline{\mathbf W}_i^{\mathrm c}
\big(\overline{\mathbf W}_i^{\mathrm c}\big)^H.
\label{eq:global_comm_covariance}
\end{align}
This allows the sensing processor to exploit
the statistical structure of the communication echo
for target-state estimation without knowing the instantaneous 
transmitted symbols.

\subsubsection{Unknown-Covariance (UC) Case}
Neither the communication waveform nor its covariance are
available to the sensing processor. The lack of covariance
knowledge introduces additional uncertainty that may
degrade target-state estimation accuracy.

We use $\chi\in\{\mathrm{KW},\mathrm{KC},\mathrm{UC}\}$
to index these conditions. In the following sections, we derive
and compare the corresponding target-state CRBs to
quantify the impact of waveform and covariance knowledge
on sensing accuracy.

\section{Knowledge-Dependent Sensing Bounds}
\label{sec:crb_three}

For each knowledge condition, we first derive the joint FIM, eliminate the nuisance parameters to obtain the target-state equivalent FIM, and then establish the corresponding position–velocity CRBs. We subsequently characterize the information differences and CRB degradation associated with reduced receiver knowledge.

\subsection{Sensing Bounds for the Known-Waveform Case}
\label{subsec:KW_fim}

In the known-waveform case, the sensing processor knows both the ZC probing signal and the communication waveform. Conditioned on the transmitted communication waveform, the observation in \eqref{eq:stacked_observation} follows
\begin{equation}
\mathbf y_{i,l}\mid\overline{\mathbf x}_i^{\mathrm c}[l]
\sim\mathcal{CN}\!\left(
\boldsymbol\mu_{i,l}^{\mathrm{KW}}(\boldsymbol\eta),
\mathbf C_{\mathrm z,i,l}
\right),
\label{eq:KW_observation}
\end{equation}
where
\begin{equation}
\boldsymbol\mu_{i,l}^{\mathrm{KW}}
=\boldsymbol\mu_{i,l}^{\mathrm z}
+\mathbf A_{i,l}\overline{\mathbf W}_i^{\mathrm c}\mathbf s_i[l].
\label{eq:KW_mean}
\end{equation}
Conditioned on the transmitted communication waveform, the unknown parameter $\boldsymbol\eta$ enters the likelihood only through the mean, whereas $\mathbf C_{\mathrm z,i,l}$ is independent of $\boldsymbol\eta$. Hence, the FIM depends solely on the derivatives of $\boldsymbol\mu_{i,l}^{\mathrm{KW}}$ \cite{Besson_SBL_2013}.

For each real-valued parameter $\eta_a$, define
\begin{equation}
\begin{aligned}
\mathbf A_{a,i,l}
&\triangleq \frac{\partial\mathbf A_{i,l}}{\partial\eta_a},
&\mathbf d_{a,i,l}^{\mathrm z}
&\triangleq \frac{\partial\boldsymbol\mu_{i,l}^{\mathrm z}}{\partial\eta_a},
&\mathbf D_{a,i,l}^{\mathrm c}
&\triangleq \mathbf A_{a,i,l}\overline{\mathbf W}_i^{\mathrm c},
\end{aligned}
\label{eq:KW_derivative_definitions}
\end{equation}
which gives
\begin{equation}
\mathbf d_{a,i,l}^{\mathrm{KW}}
\triangleq
\frac{\partial\boldsymbol\mu_{i,l}^{\mathrm{KW}}}{\partial\eta_a}
=\mathbf d_{a,i,l}^{\mathrm z}
+\mathbf D_{a,i,l}^{\mathrm c}\mathbf s_i[l],
\label{eq:KW_mean_derivative}
\end{equation}
for given precoders and communication-symbol realization. Using the proper complex Gaussian FIM and the independence of the receiver noise across resource elements, the conditional joint FIM becomes
\begin{equation}
[
\mathbf J^{\mathrm{KW}}(\boldsymbol\eta\mid\mathbf x^{\mathrm c})
]_{a,b}
=2\Re\Big\{
\sum_{i,l}(\mathbf d_{a,i,l}^{\mathrm{KW}})^H
\mathbf C_{\mathrm z,i,l}^{-1}
\mathbf d_{b,i,l}^{\mathrm{KW}}
\Big\},
\label{eq:KW_conditional_FIM}
\end{equation}
where $\mathbf x^{\mathrm c}$ stacks the communication waveforms within the CPI.

Although $\mathbf x^{\mathrm c}$ is available at the sensing processor in the known-waveform case, the conditional FIM in \eqref{eq:KW_conditional_FIM} depends on the particular realization of the communication symbols. To obtain a realization-independent criterion for knowledge comparison and precoder design, we average the conditional FIM over the communication symbols while keeping the precoders fixed:
\begin{equation}
\mathbf J^{\mathrm{KW}}(\boldsymbol\eta)
\triangleq
\mathbb E_{\mathbf s}\!\left\{
\mathbf J^{\mathrm{KW}}(\boldsymbol\eta\mid\mathbf x^{\mathrm c})
\right\},
\label{eq:KW_averaged_FIM}
\end{equation}
where $\mathbf s$ collects the communication symbols over the CPI.

Substituting \eqref{eq:KW_mean_derivative} into \eqref{eq:KW_conditional_FIM} produces probing-only, probing-communication cross, and communication-only terms. Since $\mathbb E\{\mathbf s_i[l]\}=\mathbf 0$ and
$\mathbb E\{\mathbf s_i[l]\mathbf s_i^H[l]\}=\mathbf I_K$, the cross terms vanish, while the communication-only term satisfies
\begin{align}
&\mathbb E\!\{
\mathbf s_i^H[l]
\left(\mathbf D_{a,i,l}^{\mathrm c}\right)^H
\mathbf C_{\mathrm z,i,l}^{-1}
\mathbf D_{b,i,l}^{\mathrm c}\mathbf s_i[l]
\}
\nonumber\\
&\qquad\qquad\qquad=
\operatorname{tr}\![
\left(\mathbf D_{a,i,l}^{\mathrm c}\right)^H
\mathbf C_{\mathrm z,i,l}^{-1}
\mathbf D_{b,i,l}^{\mathrm c}
].
\label{eq:KW_quadratic_average}
\end{align}
Consequently, the data-averaged joint FIM is given by
\begin{align}
[\mathbf J^{\mathrm{KW}}]_{a,b}
={}&2\Re\big\{
\sum_{i,l}
(\mathbf d_{a,i,l}^{\mathrm z})^H
\mathbf C_{\mathrm z,i,l}^{-1}
\mathbf d_{b,i,l}^{\mathrm z}
\big\}
\nonumber\\
&+2\Re\Big\{
\sum_{i,l}
\operatorname{tr}\![
(\mathbf D_{a,i,l}^{\mathrm c})^H
\mathbf C_{\mathrm z,i,l}^{-1}
\mathbf D_{b,i,l}^{\mathrm c}
]
\Big\}.
\label{eq:J_KW_new}
\end{align}
The two terms in \eqref{eq:J_KW_new} quantify the sensing information carried by the dedicated probing signal and the known communication waveform, respectively.

The FIM in \eqref{eq:J_KW_new} characterizes the joint information about the target state $\boldsymbol\vartheta$ and the unknown scattering parameters $\boldsymbol\xi$. Since $\boldsymbol\xi$ is a nuisance parameter for localization and velocity estimation, we partition $\boldsymbol\eta=[\boldsymbol\vartheta^T,
\boldsymbol\xi^T]^T$, and write
\begin{equation}
\mathbf J^{\mathrm{KW}}
=
\begin{bmatrix}
\mathbf J_{\vartheta\vartheta}^{\mathrm{KW}}
&\mathbf J_{\vartheta\xi}^{\mathrm{KW}}\\
\mathbf J_{\xi\vartheta}^{\mathrm{KW}}
&\mathbf J_{\xi\xi}^{\mathrm{KW}}
\end{bmatrix}.
\label{eq:KW_FIM_partition}
\end{equation}
Eliminating $\boldsymbol\xi$ through the Schur complement gives the EFIM for $\boldsymbol\vartheta$:
\begin{equation}
\mathbf J_{\mathrm{eq}}^{\mathrm{KW}}
=
\mathbf J_{\vartheta\vartheta}^{\mathrm{KW}}
-\mathbf J_{\vartheta\xi}^{\mathrm{KW}}
\left(\mathbf J_{\xi\xi}^{\mathrm{KW}}\right)^\dagger
\mathbf J_{\xi\vartheta}^{\mathrm{KW}}.
\label{eq:J_eq_KW}
\end{equation}
The corresponding target-state CRB matrix is given by
\begin{equation}
\mathbf B^{\mathrm{KW}}
=\left(\mathbf J_{\mathrm{eq}}^{\mathrm{KW}}\right)^{-1}.
\label{eq:B_KW}
\end{equation}
This matrix quantifies a lower bound on the estimation error covariance of the target state.

Define the position and velocity selection matrices as $\boldsymbol\Pi_p
=\begin{bmatrix}\mathbf I_2&\mathbf 0_{2\times2}\end{bmatrix}$ and $\boldsymbol\Pi_v
=\begin{bmatrix}\mathbf 0_{2\times2}&\mathbf I_2\end{bmatrix}$. 
The position and velocity CRBs are then
\begin{align}
\mathrm{CRB}_p^{\mathrm{KW}}
&=\operatorname{tr}(
\boldsymbol\Pi_p\mathbf B^{\mathrm{KW}}\boldsymbol\Pi_p^T
),\\
\mathrm{CRB}_v^{\mathrm{KW}}
&=\operatorname{tr}(
\boldsymbol\Pi_v\mathbf B^{\mathrm{KW}}\boldsymbol\Pi_v^T
).
\label{eq:KW_position_velocity_CRB}
\end{align}
For subsequent waveform-knowledge comparison and precoder optimization, we further combine the position and velocity bounds into a scalar sensing metric.
Given nonnegative position and velocity weight factors $\omega_p$ and $\omega_v$, we define the weight matrix
$\mathbf W_{\mathrm{CRB}}
\triangleq
\operatorname{diag}(\omega_p,\omega_p,\omega_v,\omega_v)$ and  the weighted sensing bound is given by
\begin{align}
\mathrm{CRB}_w^{\mathrm{KW}}
\!\triangleq\!
\omega_p\mathrm{CRB}_p^{\mathrm{KW}}
\!+\!\omega_v\mathrm{CRB}_v^{\mathrm{KW}}
\!=\!\operatorname{tr}(
\mathbf W_{\mathrm{CRB}}\mathbf B^{\mathrm{KW}}
).
\label{eq:KW_weighted_CRB}
\end{align}

\subsection{Sensing Bounds for the Known-Covariance Case}
\label{subsec:KC_fim}

In the known-covariance case, the sensing processor knows the transmit covariance
$\mathbf Q_i^{\mathrm c}$ but not the communication waveform
$\overline{\mathbf x}_i^{\mathrm c}[l]$. Consequently, the communication-induced echo
cannot be treated as a deterministic mean component and must instead be characterized statistically. Define
\begin{equation}
\mathbf u_{i,l}^{\mathrm c}
\triangleq
\mathbf A_{i,l}\overline{\mathbf W}_i^{\mathrm c}\mathbf s_i[l].
\label{eq:comm_echo}
\end{equation}
The zero-mean, unit-covariance communication symbols imply that
$\mathbf u_{i,l}^{\mathrm c}$ has zero mean and covariance
$\mathbf A_{i,l}\mathbf Q_i^{\mathrm c}\mathbf A_{i,l}^H$. To obtain a
likelihood from this second-order description, we adopt the proper complex
Gaussian model $\mathbf u_{i,l}^{\mathrm c}
\sim\mathcal{CN}\!\left(
\mathbf 0,
\mathbf A_{i,l}\mathbf Q_i^{\mathrm c}\mathbf A_{i,l}^H
\right)$.
This model is exact for proper complex Gaussian signaling and otherwise serves as
a covariance-matched approximation.
Combining this statistical model with the deterministic probing response and the 
independent receiver noise gives
\begin{align}
\mathbf y_{i,l}
&\sim\mathcal{CN}\!\left(
\boldsymbol\mu_{i,l}^{\mathrm z}(\boldsymbol\eta),
\mathbf C_{i,l}^{\mathrm{KC}}(\boldsymbol\eta)
\right),
\label{eq:KC_observation}\\
\mathbf C_{i,l}^{\mathrm{KC}}
&=\mathbf A_{i,l}\mathbf Q_i^{\mathrm c}\mathbf A_{i,l}^H
+\mathbf C_{\mathrm z,i,l}.
\label{eq:C_KC}
\end{align}
Although the transmit
covariance $\mathbf Q_i^{\mathrm c}$ is known, the receive covariance still depends on the target-state and
scattering parameters through $\mathbf A_{i,l}$. Therefore, both the mean and
covariance derivatives contribute to the FIM.

The mean derivative is $\mathbf d_{a,i,l}^{\mathrm z}$ in
\eqref{eq:KW_derivative_definitions}. For given $\mathbf Q_i^{\mathrm c}$ and the
noise covariance, the covariance derivative with respect to the real
parameter $\eta_a$ is
\begin{align}
\mathbf C_{a,i,l}^{\mathrm{KC}}
\triangleq
\frac{\partial\mathbf C_{i,l}^{\mathrm{KC}}}{\partial\eta_a}
=\mathbf A_{a,i,l}\mathbf Q_i^{\mathrm c}\mathbf A_{i,l}^H
+\mathbf A_{i,l}\mathbf Q_i^{\mathrm c}\mathbf A_{a,i,l}^H.
\label{eq:C_KC_derivative}
\end{align}
Applying the proper complex Gaussian FIM formula and summing over the
independent resource elements yields
\begin{align}
[\mathbf J^{\mathrm{KC}}]_{a,b}
={}&2\Re\big\{
\sum_{i,l}
(\mathbf d_{a,i,l}^{\mathrm z})^H
(\mathbf C_{i,l}^{\mathrm{KC}})^{-1}
\mathbf d_{b,i,l}^{\mathrm z}
\big\}
\nonumber\\
&+\sum_{i,l}\operatorname{tr}\!\left[
(\mathbf C_{i,l}^{\mathrm{KC}})^{-1}
\mathbf C_{a,i,l}^{\mathrm{KC}}
(\mathbf C_{i,l}^{\mathrm{KC}})^{-1}
\mathbf C_{b,i,l}^{\mathrm{KC}}
\right].
\label{eq:J_KC_new}
\end{align}
Unlike the KW case, the communication echo does not contribute to the observation mean. Instead, its parameter-dependent covariance provides statistical sensing information while reducing the information extracted from the deterministic probing signal.

To extract the information relevant to the target state, we partition the joint FIM as
\begin{equation}
\mathbf J^{\mathrm{KC}}
=
\begin{bmatrix}
\mathbf J_{\vartheta\vartheta}^{\mathrm{KC}}
&\mathbf J_{\vartheta\xi}^{\mathrm{KC}}\\
\mathbf J_{\xi\vartheta}^{\mathrm{KC}}
&\mathbf J_{\xi\xi}^{\mathrm{KC}}
\end{bmatrix}.
\label{eq:KC_FIM_partition}
\end{equation}
Eliminating the nuisance scattering parameters $\boldsymbol\xi$ gives
\begin{equation}
\mathbf J_{\mathrm{eq}}^{\mathrm{KC}}
=
\mathbf J_{\vartheta\vartheta}^{\mathrm{KC}}
-\mathbf J_{\vartheta\xi}^{\mathrm{KC}}
\left(\mathbf J_{\xi\xi}^{\mathrm{KC}}\right)^\dagger
\mathbf J_{\xi\vartheta}^{\mathrm{KC}}.
\label{eq:J_eq_KC}
\end{equation}
Accordingly, with 
$\mathbf B^{\mathrm{KC}}
=\left(\mathbf J_{\mathrm{eq}}^{\mathrm{KC}}\right)^{-1}$, the weighted CRB for the known-covariance case is given by
\begin{align}
\mathrm{CRB}_w^{\mathrm{KC}}=\operatorname{tr}\!\left(
\mathbf W_{\mathrm{CRB}}\mathbf B^{\mathrm{KC}}
\right).
\label{eq:KC_CRBs}
\end{align}

\subsection{Sensing Bounds for the Unknown-Covariance Case}
\label{subsec:UC_fim}

In the unknown-covariance case, neither the instantaneous communication waveform nor its transmit covariance matrix is available to the sensing processor. We retain the covariance-based statistical echo model used in the known-covariance case, but treat the
transmit covariance as an additional nuisance parameter. 

Let
$\{\mathbf E_m\}_{m=1}^{T^2M^2}$ be a fixed real basis for the
space of $TM\times TM$ Hermitian matrices. The communication transmit covariance on
subcarrier $i$ is parameterized as
\begin{equation}
\mathbf Q_i^{\mathrm c}
=\sum_{m=1}^{T^2M^2}\psi_{i,m}\mathbf E_m,
\qquad
\mathbf Q_i^{\mathrm c}\succeq\mathbf 0,
\label{eq:Q_UC_param}
\end{equation}
where $\psi_{i,m}\in\mathbb R$. We assume one global covariance for the stacked signals transmitted by all Tx-APs on each subcarrier. It is common to all sensing receivers and remains constant over the OFDM symbols within one CPI. Collecting all covariance coefficients into 
$\boldsymbol\psi=\operatorname{col}(\{\psi_{i,m}\}_{i,m})$, the augmented
parameter vector is
\begin{equation}
\boldsymbol\zeta^{\mathrm{UC}}
=
\begin{bmatrix}
\boldsymbol\eta\\
\boldsymbol\psi
\end{bmatrix}
=
\begin{bmatrix}
\boldsymbol\vartheta\\
\boldsymbol\xi\\
\boldsymbol\psi
\end{bmatrix}.
\label{eq:UC_parameter_vector}
\end{equation}

Under this parameterization, the observation distribution is
\begin{align}
\mathbf y_{i,l}\sim\mathcal{CN}(
\boldsymbol\mu_{i,l}^{\mathrm z}(\boldsymbol\eta),
\mathbf C_{i,l}^{\mathrm{UC}}(\boldsymbol\zeta^{\mathrm{UC}})
),
\label{eq:UC_observation}
\end{align}
with 
\begin{align}
\mathbf C_{i,l}^{\mathrm{UC}}
=\mathbf A_{i,l}\mathbf Q_i^{\mathrm c}\mathbf A_{i,l}^H
+\mathbf C_{\mathrm z,i,l}.
\label{eq:C_UC}
\end{align}
Unlike in the known-covariance case, the receive covariance now 
depends on both the target-state/scattering parameters $\boldsymbol\eta$ and the unknown covariance coefficients $\boldsymbol\psi$. 
For each real component $\zeta_a^\mathrm{UC}$, define 
\begin{equation}
\mathbf d_{a,i,l}^{\mathrm{UC}}
\triangleq
\frac{\partial\boldsymbol\mu_{i,l}^{\mathrm z}}
{\partial\zeta_a^{\mathrm{UC}}},
\qquad
\mathbf C_{a,i,l}^{\mathrm{UC}}
\triangleq
\frac{\partial\mathbf C_{i,l}^{\mathrm{UC}}}
{\partial\zeta_a^{\mathrm{UC}}}.
\label{eq:UC_derivative_definitions}
\end{equation}
For a given target-state or scattering parameter $\eta_a$, the mean derivative remains
$\mathbf d_{a,i,l}^{\mathrm z}$, while the covariance derivative follows
\eqref{eq:C_KC_derivative}. In contrast, covariance coefficient $\psi_{j,m}$ affects only the covariance:
\begin{equation}
\frac{\partial\boldsymbol\mu_{i,l}^{\mathrm z}}{\partial\psi_{j,m}}
=\mathbf 0,
\qquad
\frac{\partial\mathbf C_{i,l}^{\mathrm{UC}}}{\partial\psi_{j,m}}
=\delta_{ij}\mathbf A_{i,l}\mathbf E_m\mathbf A_{i,l}^H,
\label{eq:UC_nuisance_derivative}
\end{equation}
where $\delta_{ij}$ denotes the Kronecker delta. 

Applying the proper complex Gaussian FIM to the augmented parameter vector gives 
\begin{align}
[\mathbf J^{\mathrm{UC}}]_{a,b}
={}&2\Re\Big\{
\sum_{i,l}
(\mathbf d_{a,i,l}^{\mathrm{UC}})^H
(\mathbf C_{i,l}^{\mathrm{UC}})^{-1}
\mathbf d_{b,i,l}^{\mathrm{UC}}
\Big\}
\nonumber\\
&+\sum_{i,l}\operatorname{tr}\left[
(\mathbf C_{i,l}^{\mathrm{UC}})^{-1}
\mathbf C_{a,i,l}^{\mathrm{UC}}
(\mathbf C_{i,l}^{\mathrm{UC}})^{-1}
\mathbf C_{b,i,l}^{\mathrm{UC}}
\right],
\label{eq:J_UC_joint}
\end{align}
Compared with the known-covariance case, the unknown transmit covariance matrix introduces additional nuisance parameters. Their residual coupling with the target state after scattering-parameter elimination determines the additional information loss.

Accordingly, define the aggregate nuisance vector $\boldsymbol\phi^{\mathrm{UC}}
\triangleq [\boldsymbol\xi^T~\boldsymbol\psi^T]^T$ and partition the joint FIM as 
\begin{equation}
\mathbf J^{\mathrm{UC}}
=
\begin{bmatrix}
\mathbf J_{\vartheta\vartheta}^{\mathrm{UC}}
&\mathbf J_{\vartheta\phi}^{\mathrm{UC}}\\
\mathbf J_{\phi\vartheta}^{\mathrm{UC}}
&\mathbf J_{\phi\phi}^{\mathrm{UC}}
\end{bmatrix}.
\label{eq:UC_FIM_partition}
\end{equation}
The target-state EFIM is therefore
\begin{equation}
\mathbf J_{\mathrm{eq}}^{\mathrm{UC}}
=
\mathbf J_{\vartheta\vartheta}^{\mathrm{UC}}
-\mathbf J_{\vartheta\phi}^{\mathrm{UC}}
\left(\mathbf J_{\phi\phi}^{\mathrm{UC}}\right)^\dagger
\mathbf J_{\phi\vartheta}^{\mathrm{UC}}.
\label{eq:J_eq_UC}
\end{equation}
With 
$\mathbf B^{\mathrm{UC}}
=\left(\mathbf J_{\mathrm{eq}}^{\mathrm{UC}}\right)^{-1}$, the weighted CRB becomes
\begin{align}
\mathrm{CRB}_w^{\mathrm{UC}}=\operatorname{tr}\!\left(
\mathbf W_{\mathrm{CRB}}\mathbf B^{\mathrm{UC}}
\right).
\label{eq:UC_CRBs}
\end{align}

\subsection{Information Loss and CRB Degradation}
\label{subsec:information_loss}

The preceding analysis establishes sensing bounds under the three different waveform-knowledge conditions. We now examine how the loss of receiver-side information degrades position–velocity estimation. Specifically, we distinguish the information loss caused by the unavailability of communication-waveform knowledge (KW to KC)
from the additional loss caused if also the transmit covariance is unknown (KC to UC). To isolate these effects, the comparisons are made for given precoders and identical target states, scattering coefficients, transmit covariance, and noise statistics.

\begin{prop}[Target-State Information Loss]
\label{thm:information_loss}
Since the scattering coefficients are unknown, the information losses are characterized at the target-state EFIM level after nuisance-parameter elimination. 
The target-state information loss from the known-waveform case to the known-covariance case is obtained as
\begin{equation}
\begin{aligned}
\Delta\mathbf J_{\mathrm{eq}}^{\mathrm{KW}\to\mathrm{KC}}
&\triangleq\mathbf J_{\mathrm{eq}}^{\mathrm{KW}}
-\mathbf J_{\mathrm{eq}}^{\mathrm{KC}}\\
&=(\mathbf L^{\mathrm{KW}})^T
\Delta\mathbf J_\eta^{\mathrm{KW}\to\mathrm{KC}}
\mathbf L^{\mathrm{KW}}\\
&+(\mathbf H^{\mathrm{KW}}-\mathbf H^{\mathrm{KC}})^T
\mathbf J_{\xi\xi}^{\mathrm{KC}}
(\mathbf H^{\mathrm{KW}}-\mathbf H^{\mathrm{KC}}),
\end{aligned}
\label{eq:information_loss_KW_KC}
\end{equation}
where 
\begin{equation}
\begin{aligned}
\mathbf H^{\mathrm{KW}} \triangleq
(\mathbf J_{\xi\xi}^{\mathrm{KW}})^\dagger\mathbf J_{\xi\vartheta}^{\mathrm{KW}},
~\mathbf H^{\mathrm{KC}} \triangleq
(\mathbf J_{\xi\xi}^{\mathrm{KC}})^\dagger\mathbf J_{\xi\vartheta}^{\mathrm{KC}},\\
\mathbf L^{\mathrm{KW}}\triangleq
\begin{bmatrix}\mathbf I_4\\-\mathbf H^{\mathrm{KW}}\end{bmatrix},
~
\Delta\mathbf J_{\eta}^{\mathrm{KW}\to\mathrm{KC}}
\triangleq
\mathbf J^{\mathrm{KW}}-\mathbf J^{\mathrm{KC}}.
\end{aligned}
\label{eq:scattering_elimination_maps}
\end{equation}

The target-state information loss from the known-covariance case to the unknown-covariance case is obtained as
\begin{align}
\Delta\mathbf J_{\mathrm{eq}}^{\mathrm{KC}\to\mathrm{UC}}
\triangleq\mathbf J_{\mathrm{eq}}^{\mathrm{KC}}
-\mathbf J_{\mathrm{eq}}^{\mathrm{UC}}
=
\mathbf J_{\vartheta\psi|\xi}^{\mathrm{UC}}
\left(
\mathbf J_{\psi\psi|\xi}^{\mathrm{UC}}
\right)^\dagger
\mathbf J_{\psi\vartheta|\xi}^{\mathrm{UC}},
\label{eq:information_loss_KC_UC}
\end{align}
where
\begin{align}
\mathbf J_{\vartheta\psi|\xi}^{\mathrm{UC}}
&\triangleq
\mathbf J_{\vartheta\psi}^{\mathrm{UC}}
-\mathbf J_{\vartheta\xi}^{\mathrm{UC}}
\left(
\mathbf J_{\xi\xi}^{\mathrm{UC}}
\right)^\dagger
\mathbf J_{\xi\psi}^{\mathrm{UC}},
\label{eq:Jbar_theta_psi}\\
\mathbf J_{\psi\psi|\xi}^{\mathrm{UC}}
&\triangleq
\mathbf J_{\psi\psi}^{\mathrm{UC}}
-\mathbf J_{\psi\xi}^{\mathrm{UC}}
\left(
\mathbf J_{\xi\xi}^{\mathrm{UC}}
\right)^\dagger
\mathbf J_{\xi\psi}^{\mathrm{UC}}.
\label{eq:Jbar_psi_psi}
\end{align}

Both target-state information loss matrices are positive semidefinite. Furthermore, the target-state EFIMs satisfy
\begin{equation}
\mathbf J_{\mathrm{eq}}^{\mathrm{KW}}
\succeq
\mathbf J_{\mathrm{eq}}^{\mathrm{KC}}
\succeq
\mathbf J_{\mathrm{eq}}^{\mathrm{UC}}
.
\label{eq:target_state_information_ordering}
\end{equation}
\end{prop}
\begin{IEEEproof}
See Appendix~\ref{app:loss_proof}.
\end{IEEEproof}

Equation \eqref{eq:information_loss_KW_KC} decomposes the KW-to-KC information loss into a projected joint-FIM loss and an additional term accounting for differences in target–scattering coupling. In contrast, \eqref{eq:information_loss_KC_UC} shows that the KC-to-UC loss is determined by the residual target–covariance coupling after eliminating the scattering nuisance parameters. The magnitudes of both losses depend on the multistatic geometry, cross-AP echo correlations, and precoder design.

\begin{prop}[CRB Degradation Due to Knowledge Loss]
\label{prop:exact_crb_ordering}
Under the conditions adopted for Proposition~\ref{thm:information_loss}, $\mathbf J_{\mathrm{eq}}^\chi\succ\mathbf0$ holds for
$\chi\in\{\mathrm{KW},\mathrm{KC},\mathrm{UC}\}$.
Then, the CRB-matrix differences are given by
\begin{align}
\Delta\mathbf B^{\mathrm{KW}\to\mathrm{KC}}
&\triangleq\mathbf B^{\mathrm{KC}}-\mathbf B^{\mathrm{KW}}\nonumber\\
&=\mathbf B^{\mathrm{KC}}
\Delta\mathbf J_{\mathrm{eq}}^{\mathrm{KW}\to\mathrm{KC}}
\mathbf B^{\mathrm{KW}}\succeq\mathbf0,
\label{eq:crb_matrix_gap_KW_KC}\\
\Delta\mathbf B^{\mathrm{KC}\to\mathrm{UC}}
&\triangleq\mathbf B^{\mathrm{UC}}-\mathbf B^{\mathrm{KC}}\nonumber\\
&=\mathbf B^{\mathrm{UC}}
\Delta\mathbf J_{\mathrm{eq}}^{\mathrm{KC}\to\mathrm{UC}}
\mathbf B^{\mathrm{KC}}\succeq\mathbf0.
\label{eq:crb_matrix_gap_KC_UC}
\end{align}
The corresponding weighted-CRB differences are
\begin{align}
\Delta\operatorname{CRB}_{ w}^{\mathrm{KW}\to\mathrm{KC}}
&= \operatorname{tr}\!\left(
\mathbf W_{\mathrm{CRB}}\Delta\mathbf B^{\mathrm{KW}\to\mathrm{KC}}
\right)\ge0,
\label{eq:crb_scalar_gap_KW_KC}\\
\Delta\operatorname{CRB}_{ w}^{\mathrm{KC}\to\mathrm{UC}}
&= \operatorname{tr}\!\left(
\mathbf W_{\mathrm{CRB}}\Delta\mathbf B^{\mathrm{KC}\to\mathrm{UC}}
\right)\ge0.
\label{eq:crb_scalar_gap_KC_UC}
\end{align}
Consequently,
$\operatorname{CRB}_{\mathrm w}^{\mathrm{KW}}
\le\operatorname{CRB}_{\mathrm w}^{\mathrm{KC}}
\le\operatorname{CRB}_{\mathrm w}^{\mathrm{UC}}$.
\end{prop}
\begin{IEEEproof}
The inverse-difference identity yields \eqref{eq:crb_matrix_gap_KW_KC}, \eqref{eq:crb_matrix_gap_KC_UC}. Proposition 1 and the order-reversing property of matrix inversion on positive-definite matrices establish the positive semidefiniteness of both CRB differences. Taking weighted traces with the weights specified by positive semidefinite matrix $\mathbf{W}_\textrm{CRB}$ yields \eqref{eq:crb_scalar_gap_KW_KC}, \eqref{eq:crb_scalar_gap_KC_UC}.
\end{IEEEproof}


These results quantify the information and CRB differences for given precoders. When the precoders are optimized separately for each knowledge condition, the resulting performance differences also reflect knowledge-dependent transmission adaptation.

\vspace{-0.2cm}
\section{Knowledge-Aware Joint Precoding Design}
\label{sec:optimization}
We next develop knowledge-aware joint precoding designs that minimize the weighted position–velocity CRB subject to downlink sum-rate and per-AP power constraints. While the constraints are common to all three knowledge conditions, the sensing objective and its dependence on the precoders differ.

\vspace{-0.2cm}
\subsection{Problem Formulation}
\label{subsec:problem_formulation}
For $\chi\in\{\mathrm{KW},\mathrm{KC},\mathrm{UC}\}$, the joint design problem for the sensing and communication precoders $\mathcal V=\{\mathbf w_{t,i}^{\mathrm s}, \mathbf W_{t,i}^{\mathrm c}:t\in\mathcal T,\,
0\le i<N_{\mathrm s}\}$  can be formulated as
\begin{equation}
\begin{aligned}
\min_{\mathcal V}\ &\operatorname{CRB}_{ w}^{\chi}(\mathcal V),\\
\textrm{s.t.}\quad &R_{\mathrm c}(\mathcal V)\ge R_{\min},\\
&\mathcal P_t(\mathcal V)\le P_{t,\max},\quad \forall t\in\mathcal{T},
\end{aligned}
\label{eq:three_design_problems}
\end{equation}
where $R_{\min}$ is the required minimum sum rate. 
Problem~\eqref{eq:three_design_problems} is nonconvex due to both the CRB objective and the coupled rate constraint. We therefore solve it iteratively using WMMSE and SCA. Let $\mathcal V^{(n)}$ denote the precoders in iteration $n$. We first construct the WMMSE-based inner approximation of the rate constraint and then develop knowledge-specific SCA updates for the sensing objective.

\subsection{WMMSE-Based Inner Approximation of the Rate Constraint}
\label{subsec:wmmse_rate_approximation}

We handle the coupled sum-rate constraint using a weighted minimum mean-squared error (WMMSE)-based concave lower bound \cite{Shi_WMMSE_2011}. For each user--subcarrier pair, we introduce a scalar receive equalizer $u_{k,i}\in\mathbb C$ and let $\widehat s_{k,i}[l]=u_{k,i}^*y_{k,i}^{\mathrm c}[l]$.
The corresponding average MSE is
\begin{align}
e_{k,i}(\mathcal V,u_{k,i})
&\triangleq
\frac1L\sum_{l=0}^{L-1}
\mathbb E\!\left[
\left|
u_{k,i}^*y_{k,i}^{\mathrm c}[l]-s_{k,i}[l]
\right|^2
\right]
\nonumber\\
&=
1-2\Re\!\left\{u_{k,i}^*d_{k,i,k}\right\}
+|u_{k,i}|^2T_{k,i},
\label{eq:wmmse_mse}
\end{align}
where $T_{k,i}
 \triangleq
\sum_{j=1}^K|d_{k,i,j}|^2
+\bar I_{k,i}^{\mathrm s}
+\sigma_{\mathrm c}^2$ denotes the total average received power.

For given precoders $\mathcal V$, the optimal linear MMSE equalizer is given by 
\begin{align}
    u_{k,i}^\mathrm{MMSE}
    = {d_{k,i,k}}/{T_{k,i}},
\end{align}
and the corresponding minimum MSE satisfies
\begin{align}\label{eq:MSE--SINR relation}
    e_{k,i}^{\mathrm{MMSE}}
    &= \min_{u_{k,i}\in\mathbb C}
    e_{k,i}(\mathcal V,u_{k,i})
    \nonumber\\
    &=1-\frac{|d_{k,i,k}|^2}{T_{k,i}}
    =\frac{1}{1+\operatorname{SINR}_{k,i}}.
\end{align}
Introducing an auxiliary weight $q_{k,i}>0$ and using $-\ln a=\max_{q>0}\{\ln q-qa+1\}$ gives the exact WMMSE representation 
\begin{align}\label{eq:WMMSE rep}
&\log_2\!\left(
1+\operatorname{SINR}_{k,i}(\mathcal V)
\right)
\nonumber\\
&\quad=
\max_{\substack{u_{k,i}\in\mathbb C\\q_{k,i}>0}}
\frac{
\ln q_{k,i}
-q_{k,i}e_{k,i}(\mathcal V,u_{k,i})
+1
}{\ln 2}.
\end{align}
In iteration $n$, given the current precoders $\mathcal V^{(n)}$, the WMMSE auxiliary variables are set to their maximizing values
\begin{equation}
u_{k,i}^{(n)}
=
\frac{d_{k,i,k}^{(n)}}{T_{k,i}^{(n)}},
\qquad
q_{k,i}^{(n)}
=
\frac{1}{
e_{k,i}(
\mathcal V^{(n)},u_{k,i}^{(n)}
)
}.
\label{eq:wmmse_aux}
\end{equation}
Fixing the auxiliary variables as in \eqref{eq:wmmse_aux} yields the following concave rate lower bound:
\begin{equation}
\underline R_{k,i}^{(n)}(\mathcal V)
\triangleq
\frac{
\ln q_{k,i}^{(n)}
-q_{k,i}^{(n)}
e_{k,i}\big(
\mathcal V,u_{k,i}^{(n)}
\big)
+1
}{\ln 2}.
\label{eq:wmmse_rate}
\end{equation}
Since $e_{k,i}(\mathcal V,u_{k,i}^{(n)})$ is convex
quadratic in the precoders,
$\underline R_{k,i}^{(n)}(\mathcal V)$ is concave.
Moreover, from \eqref{eq:WMMSE rep},
$\underline R_{k,i}^{(n)}(\mathcal V)
\leq
\log_2\!\left(
1+\operatorname{SINR}_{k,i}(\mathcal V)
\right)$
for any $\mathcal V$, with equality and matching
first-order derivatives at
$\mathcal V=\mathcal V^{(n)}$.

Summing these per-user lower bounds gives the concave lower bound on the normalized sum rate,
\begin{equation}
\label{lw_rate}
\underline R_{\mathrm c}^{(n)}(\mathcal V)
\triangleq
\frac1{N_{\mathrm s}}
\sum_{i=0}^{N_{\mathrm s}-1}
\sum_{k=1}^K
\underline R_{k,i}^{(n)}(\mathcal V).
\end{equation}
Hence, a feasible inner approximation of the communication constraint at iteration $n$ is  
\begin{equation}
\underline R_{\mathrm c}^{(n)}(\mathcal V)
\geq R_{\min}.
\end{equation}
Since the communication model is common to the three sensing-knowledge conditions, the same WMMSE-based inner approximation can be used for all three precoder-design problems.

\vspace{-0.2cm}
\subsection{SCA for the Known-Waveform Case}
\label{subsec:KW_design}
In the KW case, the observation mean is linear in the
precoders, while the receive covariance is independent
of them. Consequently, the data-averaged FIM admits
a quadratic Gram representation. We exploit this
structure to construct a global affine FIM lower
bound that is tight at the current iterate
$\mathcal V^{(n)}$. Combined with the CRB epigraph
reformulation, the WMMSE rate approximation, and the
power constraints, this bound yields a convex
subproblem for updating the precoders.

To expose this structure, let
$\mathbf v_i\in\mathbb C^{TM(K+1)}$ collect the sensing and vectorized
communication precoders of subcarrier $i$, and let $d_\eta=4+2TR$. Define
$\mathbf D_{i,l}^{\mathrm{KW}}(\mathbf v_i)$ through its $a$-th column as
\begin{equation}
\big[\mathbf D_{i,l}^{\mathrm{KW}}(\mathbf v_i)\big]_{:,a}
=
\begin{bmatrix}
\mathbf C_{\mathrm z,i,l}^{-1/2}\mathbf d_{a,i,l}^{\mathrm z}\\
\operatorname{vec}\!\left(
\mathbf C_{\mathrm z,i,l}^{-1/2}\mathbf D_{a,i,l}^{\mathrm c}
\right)
\end{bmatrix}.
\label{eq:KW_factor}
\end{equation}
For given nominal target and scattering parameters,
$\mathbf D_{i,l}^{\mathrm{KW}}(\mathbf v_i)$ is linear in $\mathbf v_i$.
Using
$\operatorname{vec}(\mathbf X)^H\operatorname{vec}(\mathbf Y)
=\operatorname{tr}(\mathbf X^H\mathbf Y)$, the joint FIM in \eqref{eq:J_KW_new} can be written as
\begin{equation}
\mathbf J^{\mathrm{KW}}(\mathcal V)
=
2\Re\Big\{
\sum_{i,l}
(\mathbf D_{i,l}^{\mathrm{KW}})^H
\mathbf D_{i,l}^{\mathrm{KW}}
\Big\}.
\label{eq:KW_gram}
\end{equation}
In the current iteration $n$, let
$\mathbf D=\mathbf D_{i,l}^{\mathrm{KW}}(\mathbf v_i)$ and
$\mathbf D^{(n)}
=\mathbf D_{i,l}^{\mathrm{KW}}(\mathbf v_i^{(n)})$.
Applying $(\mathbf D-\mathbf D^{(n)})^H
(\mathbf D-\mathbf D^{(n)})
\succeq\mathbf0$ to each Gram term gives the following affine lower bound on the joint FIM:
\begin{align}
\underline{\mathbf J}^{\mathrm{KW},(n)}(\mathcal V)
=2\Re\Big\{\sum_{i,l}\big[
&(\mathbf D^{(n)})^H\mathbf D
+\mathbf D^H\mathbf D^{(n)}
\nonumber\\
&-(\mathbf D^{(n)})^H\mathbf D^{(n)}
\big]\Big\}.
\label{eq:KW_affine_FIM}
\end{align}
Hence, $\underline{\mathbf J}^{\mathrm{KW},(n)}(\mathcal V)
\preceq
\mathbf J^{\mathrm{KW}}(\mathcal V)$ for all $\mathcal V$, with equality and matching first-order variation at 
$\mathcal V = \mathcal V^{(n)}$. 

The sensing objective depends on the target-state EFIM obtained after eliminating the scattering nuisance parameters. To construct a convex majorizer of the CRB, we first introduce a real symmetric matrix
$\mathbf S\succeq\mathbf0$ as a lower bound on the target-state EFIM.
Partitioning the affine FIM according to
$\boldsymbol\eta=[\boldsymbol\vartheta^T,\boldsymbol\xi^T]^T$, we impose
\begin{equation}
\begin{bmatrix}
\underline{\mathbf J}_{\vartheta\vartheta}^{\mathrm{KW},(n)}
-\mathbf S
&
\underline{\mathbf J}_{\vartheta\xi}^{\mathrm{KW},(n)}
\\
\underline{\mathbf J}_{\xi\vartheta}^{\mathrm{KW},(n)}
&
\underline{\mathbf J}_{\xi\xi}^{\mathrm{KW},(n)}
\end{bmatrix}
\succeq\mathbf0.
\label{eq:KW_schur}
\end{equation}
Since $\mathbf J^{\mathrm{KW}}(\mathcal V)
-\mathbf J^{\mathrm{KW},(n)}(\mathcal V)
\succeq \mathbf 0$,
the block matrix in \eqref{eq:KW_schur} remains positive
semidefinite when the affine FIM is replaced
by the original FIM.
The generalized Schur complement then yields
$\mathbf S\preceq
\mathbf J_{\mathrm{eq}}^{\mathrm{KW}}(\mathcal V)$.

To obtain a convex epigraph of the CRB upper bound, introduce real symmetric matrices
$\mathbf U_{\mathrm p},\mathbf U_{\mathrm v}\in\mathbb R^{2\times2}$ and
impose
\begin{equation}
\begin{bmatrix}
\mathbf U_{\mathrm p}&\boldsymbol\Pi_{\mathrm p}\\
\boldsymbol\Pi_{\mathrm p}^T&\mathbf S
\end{bmatrix}
\succeq\mathbf0,
\qquad
\begin{bmatrix}
\mathbf U_{\mathrm v}&\boldsymbol\Pi_{\mathrm v}\\
\boldsymbol\Pi_{\mathrm v}^T&\mathbf S
\end{bmatrix}
\succeq\mathbf0.
\label{eq:KW_epigraphs}
\end{equation}
Since $\boldsymbol\Pi_{\mathrm p}$ and $\boldsymbol\Pi_{\mathrm v}$ jointly
span the four-dimensional target-state space, \eqref{eq:KW_epigraphs} implies $\mathbf S\succ\mathbf0$. By the Schur complement,
\begin{align}
\mathbf U_{\mathrm p}
\succeq
\boldsymbol\Pi_{\mathrm p}\mathbf S^{-1}\boldsymbol\Pi_{\mathrm p}^T,
\qquad
\mathbf U_{\mathrm v}
\succeq
\boldsymbol\Pi_{\mathrm v}\mathbf S^{-1}\boldsymbol\Pi_{\mathrm v}^T.    
\end{align}
Together with 
$\mathbf S\preceq\mathbf J_{\mathrm{eq}}^{\mathrm{KW}}$, this yields
$\omega_{\mathrm p}\operatorname{tr}(\mathbf U_{\mathrm p})
+\omega_{\mathrm v}\operatorname{tr}(\mathbf U_{\mathrm v})\ge\mathrm{CRB}_w^\mathrm{KW}$, providing a convex upper bound on the sensing objective.

Combining this sensing surrogate with the WMMSE-based inner approximation from
Section~\ref{subsec:wmmse_rate_approximation} and the original transmit-power
constraints yields the following convex problem in iteration $n$:
\begin{equation}
\begin{aligned}
\min_{\mathcal V,\mathbf S,\mathbf U_{\mathrm p},\mathbf U_{\mathrm v}}
&
\omega_{\mathrm p}\operatorname{tr}(\mathbf U_{\mathrm p})
+\omega_{\mathrm v}\operatorname{tr}(\mathbf U_{\mathrm v}) +\kappa\sum_i
\|\mathbf v_i-\mathbf v_i^{(n)}\|_2^2\\
\mathrm{s.t.}\quad&
\eqref{eq:KW_schur},\quad
\eqref{eq:KW_epigraphs},\quad
\mathbf S\succeq\mathbf0,\\
&
\underline R_{\mathrm c}^{(n)}(\mathcal V)
\ge R_{\min},\\
&
\mathcal P_t(\mathcal V)\le P_{t,\max},
\quad\forall t\in\mathcal T.
\end{aligned}
\label{eq:KW_subproblem}
\end{equation}
Here, the proximal term with $\kappa\ge0$ regularizes the precoder update and improves numerical stability. In iteration $n$, the WMMSE auxiliary variables are
updated using $\mathcal V^{(n)}$, and the affine FIM lower bound is constructed at the same point.
Solving \eqref{eq:KW_subproblem} then yields the updated precoders $\mathcal V^{(n+1)}$.

Starting from a feasible iterate, the WMMSE lower bound is tight at $\mathcal V^{(n)}$, so the current point is feasible for \eqref{eq:KW_subproblem}, while any solution satisfying the inner rate constraint remains feasible for the original rate constraint. Let $f^{\mathrm{KW}}(\mathcal V)\triangleq\mathrm{CRB}_w^\mathrm{KW}(\mathcal{V})$. 
At $\mathcal V^{(n)}$, the auxiliary
matrices can be chosen such that the sensing majorizer equals 
$f^{\mathrm{KW}}(\mathcal V^{(n)})$, while the proximal term
vanishes.
Since the majorizer upper-bounds the original CRB
objective, the optimal solution of \eqref{eq:KW_subproblem} satisfies
\begin{align}
f^{\mathrm{KW}}(\mathcal V^{(n+1)})
\!+\!\kappa\sum_i
\|\mathbf v_i^{(n+1)}\!-\!\mathbf v_i^{(n)}\|_2^2
\le
f^{\mathrm{KW}}(\mathcal V^{(n)}).
\end{align}

Hence, the weighted CRB is nonincreasing over the SCA iterations, while feasibility is preserved for any feasible initialization. The resulting procedure is summarized in Algorithm~\ref{alg:KW_new}.


\begin{algorithm}[!t]
\caption{SCA-Based Joint Precoding for the KW Case}
\label{alg:KW_new}
\begin{small}
\begin{algorithmic}[1]
\REQUIRE Feasible initial precoders
$\mathcal V^{(0)}$; $R_{\min}$; $\kappa\ge0$;
tolerance $\epsilon$.
\ENSURE Optimized precoders $\mathcal V^\star$.
\STATE {Set $n\leftarrow0$.}
\REPEAT
\STATE {Update the WMMSE  factors $\{u_{k,i}^{(n)},q_{k,i}^{(n)}\}$
via \eqref{eq:wmmse_aux}.}
\STATE {Construct the concave rate lower bound
$\underline R_{\mathrm c}^{(n)}$
via \eqref{eq:wmmse_rate}, \eqref{lw_rate}.}
\STATE {Evaluate
$\mathbf D_{i,l}^{\mathrm{KW}}(\mathbf v_i^{(n)})$
from \eqref{eq:KW_factor} and construct
the affine FIM $\underline{\mathbf J}^{\mathrm{KW},(n)}$
via \eqref{eq:KW_affine_FIM}.}
\STATE {Form the Schur-complement and CRB epigraph
constraints \eqref{eq:KW_schur}, \eqref{eq:KW_epigraphs}.
\STATE Solve \eqref{eq:KW_subproblem}
to obtain $\mathcal V^{(n+1)}$;
set $n\leftarrow n+1$.}
\UNTIL{the relative weighted-CRB change
is below $\epsilon$}
\STATE {\textbf{return}
$\mathcal V^\star\leftarrow\mathcal V^{(n)}$.}
\end{algorithmic} 
\end{small} 
\end{algorithm}

\subsection{Proximal SCA for the Covariance-Based Cases}
\label{subsec:covariance_design}
For KC and UC, the communication-induced receive covariance depends on the precoders and enters the FIM through both inverse-covariance weighting and covariance derivatives. Therefore, the affine Gram minorization used for KW is not directly applicable. Instead, we construct a proximal first-order approximation of the weighted CRB and employ a descent test to ensure that each accepted update reduces the original objective. The UC case further accounts for the unknown transmit covariance through additional nuisance parameters.


\subsubsection{CRB Gradient and Surrogate Construction}

Let $\chi\in\{\mathrm{KC},\mathrm{UC}\}$ index the two covariance-based knowledge conditions, and define $f^\chi=\operatorname{tr}(\mathbf W_{\mathrm{CRB}}\mathbf B^\chi)$ with
$\mathbf B^\chi=(\mathbf J_{\mathrm{eq}}^\chi)^{-1}$. On a smooth identifiable
region where $\mathbf J_{\mathrm{eq}}^\chi\succ\mathbf{0}$, its differential is
\begin{equation}
\mathrm d f^\chi
=
-\operatorname{tr}\!\left[
\mathbf W_{\mathrm{CRB}}\mathbf B^\chi
(\mathrm d\mathbf J_{\mathrm{eq}}^\chi)\mathbf B^\chi
\right].
\label{eq:crb_differential}
\end{equation}
Thus, evaluating the CRB gradient reduces to propagating a precoder perturbation through the FIM and the subsequent nuisance-parameter elimination.

When differentiating with respect to the precoders, the nominal target and scattering parameters are fixed, whereas the communication covariance varies with $\overline{\mathbf W}_i^{\mathrm c}$. In particular,
\begin{align}
\mathrm d\mathbf C^{-1}
&=
-\mathbf C^{-1}(\mathrm d\mathbf C)\mathbf C^{-1},
\label{eq:inverse_covariance_differential}\\
\mathrm d\mathbf Q_i^{\mathrm c}
&=
(\mathrm d\overline{\mathbf W}_i^{\mathrm c})
(\overline{\mathbf W}_i^{\mathrm c})^H
+
\overline{\mathbf W}_i^{\mathrm c}
(\mathrm d\overline{\mathbf W}_i^{\mathrm c})^H.
\label{eq:Q_design_differential}
\end{align}
Since $\mathbf A_{i,l}$ is fixed during the precoder update,
\begin{align} 
    \mathrm d\mathbf C_{i,l}^\chi
=
\mathbf A_{i,l}
(\mathrm d\mathbf Q_i^{\mathrm c})
\mathbf A_{i,l}^H.
\end{align}
Together with the parameter derivatives derived in Section III, these relations capture all precoder dependencies of the Gaussian FIM. Differentiating the FIM then yields the block variations $\mathrm d\mathbf{J}_{ab}^\chi$.

The remaining step is to propagate these FIM variations through the nuisance
elimination. Let $\boldsymbol\phi$ denote the nuisance vector and, in a fixed reduced nuisance coordinate system, define $\mathbf K^\chi=(\mathbf J_{\phi\phi}^\chi)^{-1}$. Differentiating the Schur complement $\mathbf J_{\mathrm{eq}}^\chi = \mathbf J_{\vartheta\vartheta}^\chi-\mathbf J_{\vartheta\phi}^\chi\mathbf{K}^\chi\mathbf J_{\phi\vartheta}^\chi$ gives
\begin{align}
\mathrm d\mathbf J_{\mathrm{eq}}^\chi
={}&
\mathrm d\mathbf J_{\vartheta\vartheta}^\chi
-(\mathrm d\mathbf J_{\vartheta\phi}^\chi)
\mathbf K^\chi\mathbf J_{\phi\vartheta}^\chi-
\mathbf J_{\vartheta\phi}^\chi\mathbf K^\chi
(\mathrm d\mathbf J_{\phi\vartheta}^\chi)
\nonumber\\
&+
\mathbf J_{\vartheta\phi}^\chi\mathbf K^\chi
(\mathrm d\mathbf J_{\phi\phi}^\chi)
\mathbf K^\chi\mathbf J_{\phi\vartheta}^\chi.
\label{eq:schur_differential}
\end{align}
For the unknown-covariance case, $\boldsymbol\phi$ contains both scattering and covariance nuisance parameters. Redundant nuisance directions are removed using a fixed local coordinate basis so that $\mathbf J_{\phi\phi}^\chi$ remains nonsingular within the differentiation neighborhood.

Combining \eqref{eq:crb_differential}--\eqref{eq:schur_differential} yields
the Wirtinger gradient with respect to the complex precoders, defined through
\begin{equation}
\mathrm d f^\chi
=
2\Re\Big\{
\sum_i
\left\langle
\nabla_{\mathbf v_i^*}f^\chi,\mathrm d\mathbf v_i
\right\rangle
\Big\}.
\label{eq:wirtinger_gradient}
\end{equation}
In iteration $n$, we form the proximal first-order model
\begin{align}
\widehat f^{\chi,(n)}(\mathcal V)
={}&
f^\chi(\mathcal V^{(n)})+
\frac{\kappa_n}{2}
\sum_i
\|\mathbf v_i-\mathbf v_i^{(n)}\|_2^2
\nonumber\\
&+
2\Re\Big\{
\sum_i\big\langle
\nabla_{\mathbf v_i^*}f^\chi(\mathcal V^{(n)}),
\mathbf v_i-\mathbf v_i^{(n)}
\big\rangle
\Big\},
\label{eq:prox_model}
\end{align}
where $\kappa_n>0$. The quadratic proximal term makes the local model strongly convex
and limits the deviation from the current iterate. Unlike the majorizer constructed for the known-waveform design, however, \eqref{eq:prox_model} is only a local model and may not globally upper-bound $f^\chi$. An explicit acceptance test is therefore required. 

\subsubsection{Precoder Update and Convergence}
\label{subsubsec:precoder_update}

With the CRB gradient and the WMMSE auxiliary variables evaluated at $\mathcal V^{(n)}$,  a candidate precoder is obtained by solving
\begin{equation}
\begin{aligned}
\min_{\mathcal V}\quad&
\widehat f^{\chi,(n)}(\mathcal V)\\
\mathrm{s.t.}\quad&
\underline R_{\mathrm c}^{(n)}(\mathcal V)\ge R_{\min},\\
&
\mathcal P_t(\mathcal V)\le P_{t,\max},
\quad\forall t\in\mathcal T.
\end{aligned}
\label{eq:stochastic_subproblem}
\end{equation}
For $\kappa_n>0$, the objective is strongly convex, while the rate and power constraints define a convex feasible set. Since the WMMSE lower bound is tight at $\mathcal{V}^{(n)}$, a feasible current iterate remains feasible for  \eqref{eq:stochastic_subproblem}, and any feasible solution of \eqref{eq:stochastic_subproblem} also satisfies the original rate constraint. Thus, the subproblem provides a feasible candidate $\widetilde{\mathcal V}^{(n+1)}$.

Since the local CRB surrogate is not a global majorizer, feasibility alone does not guarantee descent of the true sensing objective. We therefore accept
the candidate only if it remains in the smooth identifiable region and satisfies the sufficient-decrease condition 
\begin{equation}
f^\chi(\widetilde{\mathcal V}^{(n+1)})\le
f^\chi(\mathcal V^{(n)})-
c_{\mathrm d}\sum_i
\|
\widetilde{\mathbf v}_i^{(n+1)}
-\mathbf v_i^{(n)}
\|_2^2,
\label{eq:sufficient_descent}
\end{equation}
where $c_{\mathrm d}>0$. If \eqref{eq:sufficient_descent} fails, $\kappa_n$ is increased by a factor $\rho_{\mathrm{bt}}>1$, and \eqref{eq:stochastic_subproblem} is solved again with the gradient and WMMSE variables kept fixed. Increasing $\kappa_n$ shrinks the update to the neighborhood of $\mathcal{V}^{(n)}$, yielding a more conservative local step. 
Once \eqref{eq:sufficient_descent} holds, the candidate is accepted as
$\mathcal V^{(n+1)}$, after which the gradient and WMMSE variables are updated. Since $f^\chi\ge 0$, \eqref{eq:sufficient_descent} guarantees that the accepted objective sequence is monotonically nonincreasing and bounded below. Hence, the objective values converge \cite{Scutari_SCA_2017}.
Algorithm~\ref{alg:second_order_new} summarizes the overall procedure.


\begin{algorithm}[!t]
\caption{Proximal SCA-Based Joint Precoding for KC and UC}
\label{alg:second_order_new}
\begin{small}
\begin{algorithmic}[1]
\REQUIRE $\chi\in\{\mathrm{KC},\mathrm{UC}\}$;
feasible $\mathcal V^{(0)}$;
$R_{\min}$; $\kappa_{\mathrm{init}}>0$;
$\rho_{\mathrm{bt}}>1$, $c_{\mathrm d}>0$;
tolerance $\epsilon$.
\ENSURE Optimized precoders $\mathcal V^\star$.
\STATE Set $n\leftarrow0$.
\REPEAT
\STATE Update $\{u_{k,i}^{(n)},q_{k,i}^{(n)}\}$
using \eqref{eq:wmmse_aux} and construct
$\underline R_{\mathrm c}^{(n)}$.
\STATE Compute $\mathbf Q_i^{\mathrm c}$
and $\mathbf J^\chi$; eliminate nuisance
parameters to obtain $\mathbf J_{\mathrm{eq}}^\chi$.
\STATE Evaluate $f^\chi(\mathcal V^{(n)})$ and
$\nabla_{\mathbf v_i^*}f^\chi$ using
\eqref{eq:crb_differential}--\eqref{eq:wirtinger_gradient}.
\STATE Set $\kappa_n\leftarrow\kappa_{\mathrm{init}}$.
\REPEAT
\STATE Form $\widehat f^{\chi,(n)}$
by \eqref{eq:prox_model} and solve
\eqref{eq:stochastic_subproblem}
for $\widetilde{\mathcal V}^{(n+1)}$.
\IF{$\widetilde{\mathcal V}^{(n+1)}$
is not identifiable or fails
\eqref{eq:sufficient_descent}}
\STATE $\kappa_n\leftarrow\rho_{\mathrm{bt}}\kappa_n$.
\ENDIF
\UNTIL{the candidate is identifiable and satisfies
\eqref{eq:sufficient_descent}}
\STATE Set $\mathcal V^{(n+1)}\leftarrow
\widetilde{\mathcal V}^{(n+1)}$;
$n\leftarrow n+1$.
\UNTIL{the relative CRB and precoder changes
are below $\epsilon$}
\STATE \textbf{return}
$\mathcal V^\star\leftarrow\mathcal V^{(n)}$.
\end{algorithmic}
\end{small}
\end{algorithm}



\section{Target-State Estimation and Numerical Results}
\label{sec:simulation}
We evaluate the impact of receiver-side waveform knowledge on the sensing–communication tradeoff, spatial precoding, and signaling overhead. The system settings are summarized in Table \ref{tab:simulation_parameters}. Unless stated otherwise, the same physical scenario and resource constraints are adopted for the three knowledge conditions, with precoders optimized separately for each case. We report position and velocity root-CRBs, together with the corresponding estimation root-mean-square errors (RMSEs).

\subsection{Likelihood-Based Target-State Estimation}
\label{subsec:ml_estimation}
To evaluate the estimation accuracy achievable under the three knowledge conditions, we construct corresponding maximum-likelihood (ML) estimators and compare their RMSEs with the derived CRBs. Under the observation models from Section~\ref{sec:crb_three}, the Gaussian negative log-likelihood is
\begin{equation}
\mathcal L^\chi
=
\sum_{i,l}
\left[
\log\det\mathbf C_{i,l}^{\chi}
+
(\mathbf r_{i,l}^{\chi})^H
(\mathbf C_{i,l}^{\chi})^{-1}
\mathbf r_{i,l}^{\chi}
\right],
\label{eq:ML_general}
\end{equation}
where
$\mathbf r_{i,l}^{\chi}
=\mathbf y_{i,l}-\boldsymbol\mu_{i,l}^{\chi}$,
and $\chi\in\{\mathrm{KW},\mathrm{KC},\mathrm{UC}\}$. 
For KW, the observation mean
includes both the known probing and communication
echoes, with covariance $\mathbf C_{i,l}^{\mathrm{KW}}=\mathbf C_{z,i,l}$.
For KC and UC, only the probing echoes contribute to the mean, while the unknown communication echoes enter through the
receive covariance.

For KW, stacking the observations over all resource elements
as $\mathbf y=\operatorname{col}(\{\mathbf y_{i,l}\}_{i,l})$
yields the mean $\boldsymbol\Phi(\boldsymbol\vartheta)
\boldsymbol\beta$, where $\boldsymbol{\Phi}(\boldsymbol{\vartheta})$ collects the bistatic responses associated with the known transmitted waveforms. Since the mean is linear in the scattering coefficients, they can be analytically eliminated from the joint ML problem as
\begin{equation}
\widehat{\boldsymbol\beta}(\boldsymbol\vartheta)
=
\bigl(
\boldsymbol\Phi^H\boldsymbol\Omega^{-1}
\boldsymbol\Phi
\bigr)^\dagger
\boldsymbol\Phi^H\boldsymbol\Omega^{-1}\mathbf y,
\label{eq:ML_KW_profile}
\end{equation}
where
$\boldsymbol\Omega
=\operatorname{blkdiag}
(\{\mathbf C_{\mathrm z,i,l}\}_{i,l})$.
Substituting $\widehat{\boldsymbol\beta}(\boldsymbol\vartheta)$ into the KW negative log-likelihood yields a concentrated likelihood involving only the four target-state parameters 
$\boldsymbol\vartheta=[x,y,v_{\mathrm x},v_{\mathrm y}]^T$.

For KC and UC, we construct covariance-aware
ML estimators that account for the unknown
communication waveform through its induced
receive covariance. Unlike KW, the scattering
coefficients affect both the mean and covariance
and cannot generally be eliminated in closed form.
KC therefore jointly optimizes the target state
and scattering coefficients with the known
$\{\mathbf Q_i^{\mathrm c}\}$ fixed.
UC further treats $\{\mathbf Q_i^{\mathrm c}\}$
as unknown nuisance parameters, with one covariance
per subcarrier shared across all receivers and
OFDM symbols within the CPI. Positive
semidefiniteness is enforced through
$\mathbf Q_i^{\mathrm c}=\mathbf L_i\mathbf L_i^H$.


\begin{table}[!t]
\centering
\caption{System parameters and simulation settings.}
\label{tab:simulation_parameters}
\footnotesize
\setlength{\tabcolsep}{4pt}
\renewcommand{\arraystretch}{1.06}
\begin{tabular}{L{0.42\columnwidth} C{0.15\columnwidth} L{0.30\columnwidth}}
\toprule
Parameter & Symbol & Value \\
\midrule
Carrier frequency & $f_{\mathrm c}$ & $24$ GHz \\
Bandwidth & $B$ & $200$ MHz \\
Subcarriers & $N_{\mathrm s}$ & $64$ \\
OFDM symbols per CPI & $L$ & $64$ \\
Tx-APs / Rx-APs & $T/R$ & $2/2$ \\
Communication users & $K$ & $4$ \\
Antennas per AP & $M$ & $16$ \\
Per-AP power budget & $P_{\mathrm{t},\max}$ & $50$ dBm \\
Sensing region & -- & $[-100,100]^2$ m$^2$ \\
Target velocity range & -- & $[-20,20]$ m/s \\
Normalized scattering power & $|\beta_{t,r}|^2$ & $1$ \\
Communication noise power & $\sigma_{\mathrm c}^2$ & $-80$ dBm \\
Sensing noise power & $\sigma_{\mathrm{r}}^2$ & $-80$ dBm \\
\bottomrule
\end{tabular}
\end{table}

\subsection{Sensing--Communication Tradeoff}
\label{subsec:rate_results}

\begin{figure}[!t]
\centering 
\includegraphics[width=\linewidth]{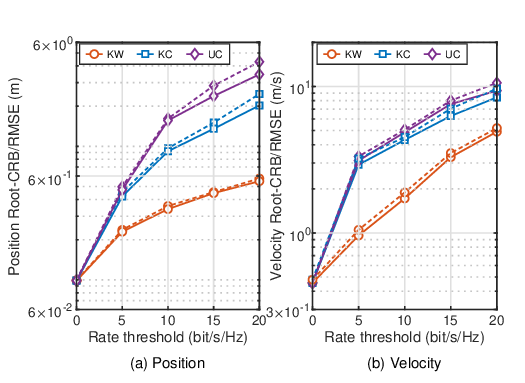}
\vspace{-0.3 cm}
\caption{Position and velocity root-CRBs (solid) and RMSEs (dashed)
versus the downlink sum-rate requirement $R_{\min}$.}
\label{fig:rate_tradeoff}  \vspace{-0.2 cm}
\end{figure}

Fig.~\ref{fig:rate_tradeoff} compares the position and velocity root-CRBs and RMSEs versus the minimum sum-rate requirement $R_{\min}$. As $R_{\min}$ increases, sensing accuracy degrades in all cases, but the degradation is considerably smaller for KW. This widening gap reflects the ability of KW to exploit communication signals as known sensing inputs, thereby reducing the competition for transmit resources between communication and dedicated probing. The smaller KC–UC gap indicates a more limited benefit from covariance knowledge in this configuration, especially for velocity estimation. The estimation RMSEs follow the same trends as the root-CRBs, supporting the predicted knowledge-dependent performance differences.



To assess the conservatism of the adopted communication performance metrics,
Table~\ref{tab:actual_rate} compares the achieved
normalized symbol-averaged sum rates with the corresponding
rate requirements $R_{\min}$. For nonzero requirements,
the achieved rates exceed $R_{\min}$ by only $0.07$--$0.24$ bit/s/Hz,
indicating that the lower bound in \eqref{eq:sum_rate_new} is tight in the
considered settings and thus provides a reasonable surrogate
for communication-constrained precoder optimization.

\begin{table}[!t]
\centering
\caption{Achieved normalized symbol-averaged sum rates (bit/s/Hz).}
\label{tab:actual_rate}
\setlength{\tabcolsep}{4pt}
\renewcommand{\arraystretch}{1.08}
\begin{tabular*}{\columnwidth}{@{\extracolsep{\fill}}c|ccccc@{}}
\toprule
$R_{\min}$ (bit/s/Hz) & 0 & 5 & 10 & 15 & 20\\
\midrule
KW & 0 & 5.24 & 10.21 & 15.14 & 20.13\\
KC & 0 & 5.16 & 10.13 & 15.11 & 20.09\\
UC & 0 & 5.16 & 10.11 & 15.11 & 20.07\\
\bottomrule
\end{tabular*}
\vspace{-0.3cm}
\end{table}

\begin{figure}[!t]
\centering \vspace{-0.0 cm}
\includegraphics[width=\linewidth]{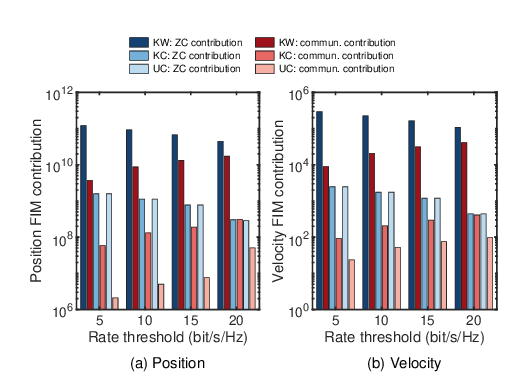}\vspace{-0.2 cm}
\caption{Position and velocity joint-FIM contributions from probing
and communication echoes for the optimized designs
versus $R_{\min}$.}
\label{fig:fim_decomposition} \vspace{-0.2 cm}
\end{figure}


To explain these performance differences, Fig.~\ref{fig:fim_decomposition} separates the probing- and communication-related contributions to the joint FIMs in \eqref{eq:J_KW_new}, \eqref{eq:J_KC_new}, and \eqref{eq:J_UC_joint}, evaluated before nuisance elimination. The probing terms generally provide the larger contributions in the considered configurations. However, KC and UC exhibit not only weaker communication-related information than KW, but also substantially reduced probing-related information. This reflects the dual role of unknown communication echoes: their parameter-dependent covariance provides statistical sensing information while downweighting the known probing response. Consequently, stronger probing illumination does not necessarily yield more sensing information when the communication waveform is unavailable. As the required rate increases, the communication contribution under KW becomes more significant, further explaining its favorable sensing–communication tradeoff.


\subsection{Knowledge-Dependent Spatial Precoding}
\begin{figure}[!t]
\centering
\includegraphics[width=\columnwidth]{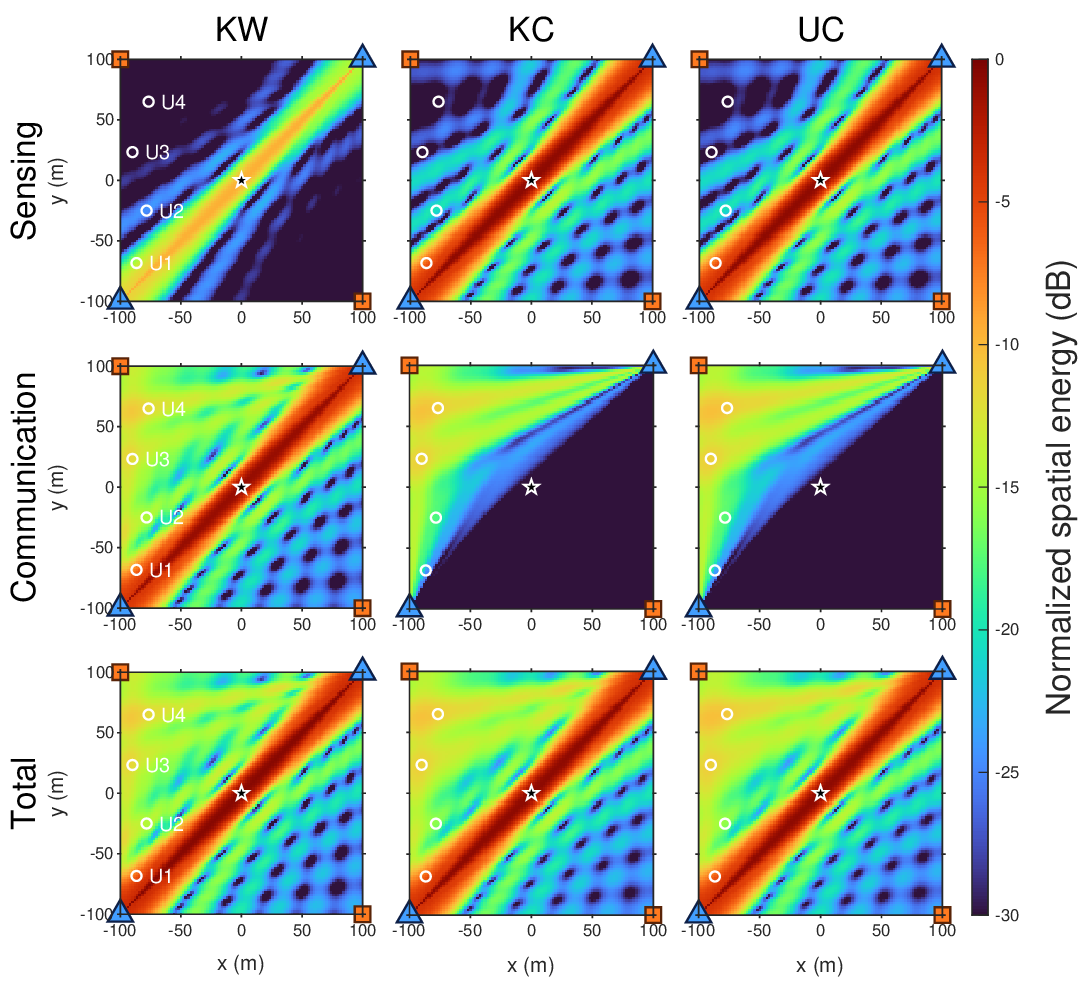}
\caption{Normalized spatial distributions of sensing, communication, and total transmit energy for KW, KC, and UC at
$R_{\min}=20$ bit/s/Hz. Blue triangles, orange squares, star markers, and white circles denote the Tx-APs, Rx-APs, target, and users, respectively.}
\label{fig:spatial_power}  \vspace{-0.2 cm}
\end{figure}

Fig.~\ref{fig:spatial_power} compares the optimized spatial energy distributions under the three waveform-knowledge conditions at $R_{\min}=20$ bit/s/Hz. For KW, the communication beams illuminate both the users and the target, allowing the known communication waveform to contribute directly to sensing. In contrast, for KC and UC, the communication beams are primarily directed toward the users, while dedicated probing provides most of the target-directed illumination. These differences highlight how receiver-side waveform knowledge affects the spatial allocation of communication and sensing energy.  The similar spatial patterns for KC and UC are consistent with their relatively small performance gap in Fig. \ref{fig:rate_tradeoff}.

\subsection{Geometry-Dependent Knowledge Gains}
\label{subsec:spatial_results}
\begin{figure}[!t]
\centering
\includegraphics[width=\columnwidth]{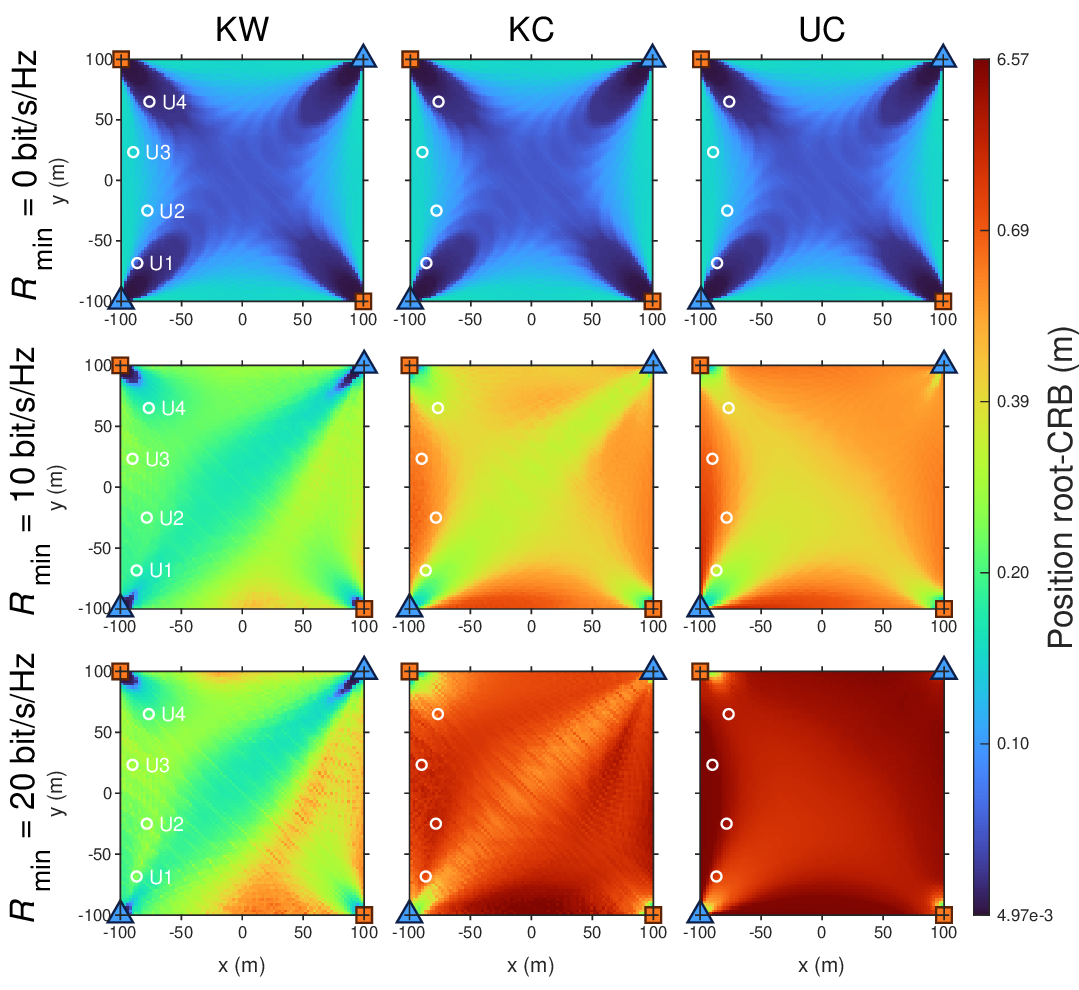}
\caption{Position root-CRB maps for KW, KC, and UC at
$R_{\min}\in\{0,10,20\}$ bit/s/Hz. Blue triangles, orange squares,
and white circles denote Tx-APs, Rx-APs, and users, respectively.}
\label{fig:spatial_crb}  \vspace{-0.2 cm}
\end{figure}

Fig.~\ref{fig:spatial_crb} compares the position root-CRB across the sensing region for different communication-rate requirements. At $R_{\min}=0$, the three cases yield identical root-CRB maps. As $R_{\min}$ increases, KW maintains a lower root-CRB over a larger portion of the sensing region, whereas KC and UC experience more pronounced degradation. The spatial variation of these performance metrics indicates that the sensing benefit of waveform knowledge depends on the multistatic geometry.

\label{subsec:geometry_results}
\begin{figure}[!t]
\centering 
\includegraphics[width=\linewidth]{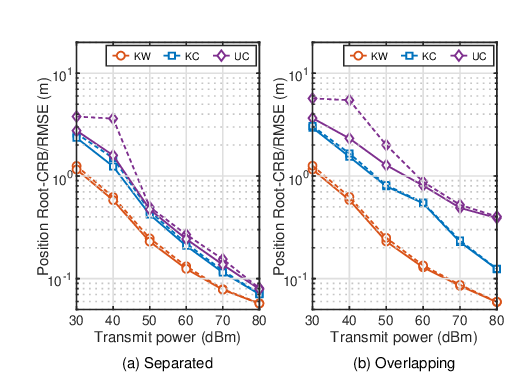} \vspace{-0.2 cm}
\caption{Position root-CRBs (solid) and RMSEs (dashed) versus transmit power for
(a) separated ($45^\circ \leq |\Delta\theta| \leq 60^\circ$) and
(b) overlapping ($|\Delta\theta| \leq 15^\circ$) user--target directions,
where $\Delta\theta$ denotes the horizontal user--target angular difference
from the Tx-AP perspective.} 
\label{fig:Geometry}
\end{figure}

Fig.~\ref{fig:Geometry} examines this dependence for separated and overlapping user–target directions. Angular overlap leads to a more pronounced degradation in KC and UC, while KW is less sensitive because the communication beams illuminating the target also provide known sensing references. Thus, the impact of user–target alignment depends strongly on the receiver-side waveform knowledge. The RMSEs exhibit similar trends, with larger deviations from the CRBs for some low-power configurations.

The benefit of covariance knowledge also becomes more pronounced for angular overlap, particularly at higher transmit powers, where KC clearly outperforms UC. This observation is consistent with the residual target–covariance coupling in \eqref{eq:information_loss_KC_UC}, showing that the additional information loss from the unknown covariance can depend strongly on the sensing geometry and operating conditions.

\begin{figure}[!t]
\centering
\includegraphics[width=\linewidth]{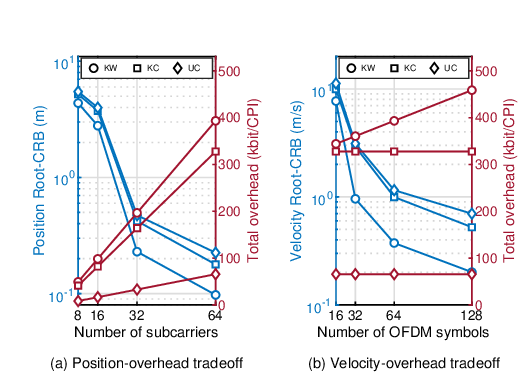} \vspace{-0.2 cm}
\caption{Sensing performance and receiver-side signaling overhead versus (a) the number of OFDM subcarriers and (b) the number of OFDM symbols.} 
\label{fig:overhead_tradeoff}
\end{figure}

\subsection{Sensing Performance and Signaling Cost}

Fig.~\ref{fig:overhead_tradeoff} compares the sensing performance and receiver-side signaling overhead versus the numbers of OFDM subcarriers and symbols. Let \(b_{\mathrm f}\), \(b_{\mathrm s}\), and \(b_{\mathrm z}\) denote the numbers of bits used to represent each real-valued component of a complex precoder coefficient, each communication symbol, and each ZC-root index, respectively. UC requires only knowledge of the sensing precoders and ZC-root indices, amounting to \(2b_{\mathrm f}TN_sM+Tb_{\mathrm z}\) bits. KC additionally requires knowledge of the communication precoders, increasing the overhead to \(2b_{\mathrm f}TN_sM(K+1)+Tb_{\mathrm z}\) bits. KW further requires knowledge of the instantaneous communication symbols in each CPI, adding \(N_sLKb_{\mathrm s}\) bits. As shown in Fig.~\ref{fig:overhead_tradeoff}(a), increasing \(N_{\mathrm s}\) improves position estimation but increases the configuration overhead due to subcarrier-dependent precoders. In Fig.~\ref{fig:overhead_tradeoff}(b), increasing \(L\) improves velocity estimation without changing the configuration overhead of KC and UC, whereas the symbol-sharing overhead of KW increases with \(L\). The configuration information can be reused across CPIs when the precoders remain unchanged, while KW requires updated communication symbols for each CPI. These results highlight the signaling cost of exploiting instantaneous waveform knowledge and its tradeoff with sensing performance.
   
\section{Conclusion}
\label{sec:conclusion}
This paper quantified the value of communication-waveform
knowledge in cell-free OFDM-ISAC. We derived position--velocity
CRBs for KW, KC, and UC, characterized the information losses
due to unavailable waveforms and unknown transmit covariance,
and developed knowledge-aware joint precoding algorithms.
Numerical results showed that waveform knowledge improves
the sensing--communication tradeoff, while the additional
benefit of covariance knowledge depends on geometry and
operating power. These gains must be weighed against the
recurring symbol-sharing cost of KW and the reusable
configuration information required by KC.

\appendices
\section{Proof of Proposition 1}
\label{app:loss_proof}

\subsubsection{KW-to-KC Information Loss}
For $\chi\in\{\mathrm{KW},\mathrm{KC}\}$,
the positive semidefiniteness of $\mathbf J^\chi$
implies
$\operatorname{range}(\mathbf J_{\xi\vartheta}^\chi)
\subseteq
\operatorname{range}(\mathbf J_{\xi\xi}^\chi)$,
where $\operatorname{range}(\cdot)$ denotes
the column space.
Hence, the matrices defined in \eqref{eq:scattering_elimination_maps} satisfy
$\mathbf J_{\xi\xi}^\chi\mathbf H^\chi
=\mathbf J_{\xi\vartheta}^\chi$.
The corresponding EFIM can be expressed as
$\mathbf J_{\mathrm{eq}}^\chi
=(\mathbf L^\chi)^T\mathbf J^\chi\mathbf L^\chi$,
where $\mathbf L^\chi
=[\mathbf I_4^T,-(\mathbf H^\chi)^T]^T$.

By definition,
\begin{align}
\Delta\mathbf J_{\mathrm{eq}}^{\mathrm{KW}\to\mathrm{KC}}
& \triangleq
\mathbf J_{\mathrm{eq}}^{\mathrm{KW}}
-\mathbf J_{\mathrm{eq}}^{\mathrm{KC}}
\nonumber\\
&=
\mathbf J_{\mathrm{eq}}^{\mathrm{KW}}
-(\mathbf L^{\mathrm{KW}})^T
\mathbf J^{\mathrm{KC}}
\mathbf L^{\mathrm{KW}}
\nonumber\\
&\quad+
(\mathbf L^{\mathrm{KW}})^T
\mathbf J^{\mathrm{KC}}
\mathbf L^{\mathrm{KW}}
-\mathbf J_{\mathrm{eq}}^{\mathrm{KC}}.
\label{eq:app_KW_KC_split}
\end{align}
The first difference in \eqref{eq:app_KW_KC_split} is
\begin{align}
\mathbf J_{\mathrm{eq}}^{\mathrm{KW}}
\!-\!(\mathbf L^{\mathrm{KW}})^T
\mathbf J^{\mathrm{KC}}
\mathbf L^{\mathrm{KW}}
& \!=\!
(\mathbf L^{\mathrm{KW}})^T
(
\mathbf J^{\mathrm{KW}}-\mathbf J^{\mathrm{KC}}
)
\mathbf L^{\mathrm{KW}}
\nonumber\\
& \!=\!
(\mathbf L^{\mathrm{KW}})^T
\Delta\mathbf J_{\eta}^{\mathrm{KW}\to\mathrm{KC}}
\mathbf L^{\mathrm{KW}}.
\label{eq:app_KW_KC_first}
\end{align}
For the second difference, expanding
$\mathbf L^{\mathrm{KW}}$ gives
\begin{align}
&(\mathbf L^{\mathrm{KW}})^T
\mathbf J^{\mathrm{KC}}
\mathbf L^{\mathrm{KW}}
-\mathbf J_{\mathrm{eq}}^{\mathrm{KC}}
\nonumber\\
& \;\;\;\;  =
(\mathbf H^{\mathrm{KW}}-\mathbf H^{\mathrm{KC}})^T
\mathbf J_{\xi\xi}^{\mathrm{KC}}
(\mathbf H^{\mathrm{KW}}-\mathbf H^{\mathrm{KC}}).
\label{eq:app_KW_KC_second}
\end{align}
Combining \eqref{eq:app_KW_KC_first} and
\eqref{eq:app_KW_KC_second} yields the decomposition in 
\eqref{eq:information_loss_KW_KC}, separating the joint-FIM information loss from the effect of different scattering-nuisance projections. 

We next prove that both terms in \eqref{eq:information_loss_KW_KC} are positive semidefinite.
Since $\mathbf J_{\xi\xi}^{\mathrm{KC}}\succeq\mathbf0$, the second term directly satisfies
\begin{equation}
(\mathbf H^{\mathrm{KW}}-\mathbf H^{\mathrm{KC}})^T
\mathbf J_{\xi\xi}^{\mathrm{KC}}
(\mathbf H^{\mathrm{KW}}-\mathbf H^{\mathrm{KC}})
\succeq\mathbf0.
\end{equation}
It remains to prove that
$\Delta\mathbf J_{\eta}^{\mathrm{KW}\to\mathrm{KC}}
\succeq\mathbf 0$.
Since $\Delta\mathbf J_{\eta}^{\mathrm{KW}\to\mathrm{KC}}$
is real and symmetric, it is sufficient to verify that its quadratic
form is nonnegative for every real direction $\mathbf u$, i.e., $\mathbf u^T
\Delta\mathbf J_{\eta}^{\mathrm{KW}\to\mathrm{KC}}
\mathbf u
\ge 0,
~
\forall\,\mathbf u$.
Accordingly, define the directional derivatives
\begin{equation}
\mathbf d_{\mathbf u,i,l}^{\mathrm z}
\triangleq
\sum_a u_a\mathbf d_{a,i,l}^{\mathrm z},
~
\mathbf A_{\mathbf u,i,l}
\triangleq
\sum_a u_a\mathbf A_{a,i,l}.
\end{equation}

To expose the positive-semidefinite structure of the FIM difference,
we prewhiten each $(i,l)$ contribution with respect to the baseline
covariance $\mathbf C_{\mathrm z,i,l}$. Specifically, the whitened
communication component is
\begin{equation}
\mathbf Z
\triangleq
\mathbf C_{\mathrm z,i,l}^{-1/2}
\mathbf A_{i,l}
(\mathbf Q_i^{\mathrm c})^{1/2}.
\end{equation}
The KC covariance can then be factorized as
\begin{equation}
\mathbf C_{i,l}^{\mathrm{KC}}
=
\mathbf C_{\mathrm z,i,l}^{1/2}
\left(
\mathbf I+\mathbf Z\mathbf Z^H
\right)
\mathbf C_{\mathrm z,i,l}^{1/2},
\end{equation}
so that, with
$\mathbf S
\triangleq
\left(
\mathbf I+\mathbf Z\mathbf Z^H
\right)^{-1}$,
its inverse becomes
\begin{equation}
\left(
\mathbf C_{i,l}^{\mathrm{KC}}
\right)^{-1}
=
\mathbf C_{\mathrm z,i,l}^{-1/2}
\mathbf S
\mathbf C_{\mathrm z,i,l}^{-1/2}.
\end{equation}

Applying the same prewhitening transformation to the directional
derivatives gives
\begin{equation}
\mathbf E_{\mathbf u}
\triangleq
\mathbf C_{\mathrm z,i,l}^{-1/2}
\mathbf A_{\mathbf u,i,l}
(\mathbf Q_i^{\mathrm c})^{1/2},
~
\mathbf m_{\mathbf u}
\triangleq
\mathbf C_{\mathrm z,i,l}^{-1/2}
\mathbf d_{\mathbf u,i,l}^{\mathrm z}.
\end{equation}
Substituting these whitened quantities into
\eqref{eq:J_KW_new} and \eqref{eq:J_KC_new} yields
\begin{align}
\mathbf u^T
\Delta\mathbf J_{\eta}^{\mathrm{KW}\to\mathrm{KC}}
\mathbf u
=
\sum_{i,l}\Big[
&2\mathbf m_{\mathbf u}^H
(\mathbf I-\mathbf S)
\mathbf m_{\mathbf u}
+2\|\mathbf E_{\mathbf u}\|_F^2
\\
&-
\big\|
\mathbf S^{1/2}
(
\mathbf E_{\mathbf u}\mathbf Z^H
+
\mathbf Z\mathbf E_{\mathbf u}^H
)
\mathbf S^{1/2}
\big\|_F^2
\Big]\nonumber.
\label{eq:app_KW_KC_direction}
\end{align}
Since $\mathbf I-\mathbf S\succeq\mathbf 0$, the first term is
nonnegative. Moreover, the singular value decomposition (SVD) of $\mathbf Z$, together with the
Cauchy--Schwarz inequality, gives
\begin{equation}
\big\|
\mathbf S^{1/2}
(
\mathbf E_{\mathbf u}\mathbf Z^H
+
\mathbf Z\mathbf E_{\mathbf u}^H
)
\mathbf S^{1/2}
\big\|_F^2
\le
2\|\mathbf E_{\mathbf u}\|_F^2.
\end{equation}
Hence, for every real direction $\mathbf u$,
\begin{equation}
\mathbf u^T
\Delta\mathbf J_\eta^{\mathrm{KW}\to\mathrm{KC}}
\mathbf u \geq 0,~ \forall\,\mathbf u
\Longrightarrow
\Delta\mathbf J_\eta^{\mathrm{KW}\to\mathrm{KC}}
\succeq \mathbf 0.
\end{equation}

\subsubsection{KC-to-UC Information Loss}

Starting from the KC-to-UC information loss,
\begin{equation}
\Delta\mathbf J_{\mathrm{eq}}^{\mathrm{KC}\to\mathrm{UC}}
=
\mathbf J_{\mathrm{eq}}^{\mathrm{KC}}
-\mathbf J_{\mathrm{eq}}^{\mathrm{UC}},
\end{equation}
we first eliminate the common scattering nuisance parameters
$\boldsymbol\xi$ from the UC FIM. The resulting FIM for
$(\boldsymbol\vartheta,\boldsymbol\psi)$ is
\begin{equation}
\begin{bmatrix}
\mathbf J_{\mathrm{eq}}^{\mathrm{KC}}
&
\mathbf J_{\vartheta\psi|\xi}^{\mathrm{UC}}
\\
\mathbf J_{\psi\vartheta|\xi}^{\mathrm{UC}}
&
\mathbf J_{\psi\psi|\xi}^{\mathrm{UC}}
\end{bmatrix}.
\end{equation}
The reduced FIM is positive semidefinite and satisfies the range condition for the generalized Schur complement. Further eliminating the covariance nuisance parameters yields
\begin{equation}
\mathbf J_{\mathrm{eq}}^{\mathrm{UC}}
=
\mathbf J_{\mathrm{eq}}^{\mathrm{KC}}
-
\mathbf J_{\vartheta\psi|\xi}^{\mathrm{UC}}
\left(
\mathbf J_{\psi\psi|\xi}^{\mathrm{UC}}
\right)^\dagger
\mathbf J_{\psi\vartheta|\xi}^{\mathrm{UC}}.
\end{equation}
Therefore,
\begin{equation}
\Delta\mathbf J_{\mathrm{eq}}^{\mathrm{KC}\to\mathrm{UC}}
=
\mathbf J_{\vartheta\psi|\xi}^{\mathrm{UC}}
\left(
\mathbf J_{\psi\psi|\xi}^{\mathrm{UC}}
\right)^\dagger
\mathbf J_{\psi\vartheta|\xi}^{\mathrm{UC}},
\end{equation}
as stated in \eqref{eq:information_loss_KC_UC}. Since
$\mathbf J_{\psi\psi|\xi}^{\mathrm{UC}}\succeq\mathbf0$,
its Moore--Penrose inverse is also positive semidefinite. Hence, $\Delta\mathbf J_{\mathrm{eq}}^{\mathrm{KC}\to\mathrm{UC}}
\succeq\mathbf0$.
Combining the two results gives
\[
\mathbf J_{\mathrm{eq}}^{\mathrm{KW}}
\succeq
\mathbf J_{\mathrm{eq}}^{\mathrm{KC}}
\succeq
\mathbf J_{\mathrm{eq}}^{\mathrm{UC}},
\]
which completes the proof.

\end{document}